%% file: v3-full-arxiv.tex
\documentclass[letterpaper]{article} 
\usepackage{aaai2027}  
\usepackage[hyphens]{url}  
\usepackage{graphicx} 
\usepackage{natbib}  
\usepackage{caption} 
\usepackage{booktabs}

\usepackage{natbib}

\usepackage{times}
\usepackage{soul}
\usepackage[hyphens]{url}
\usepackage[utf8]{inputenc}
\usepackage{graphicx}
\usepackage{amsmath}
\usepackage{amsthm}
\usepackage{booktabs}
\usepackage{algorithm}
\usepackage{algorithmic}
\usepackage[switch]{lineno}

\usepackage{graphicx}
\usepackage{forest}

\usepackage{subcaption}

\usepackage{amsmath}
\usepackage{amsfonts}      
\usepackage{siunitx}
\usepackage{niravstyle}
\usepackage{standalone}
\usepackage{tikz}
\usetikzlibrary{arrows.meta,fit,calc,shapes.multipart}
\usetikzlibrary{ backgrounds, shapes.geometric}
\usetikzlibrary{shapes, arrows, positioning}
\usepackage{pgfplots}
\pgfplotsset{compat=1.18}
\usetikzlibrary{pgfplots.statistics,positioning,fit} 
\usetikzlibrary{trees,positioning}
\tikzset{
  treenode/.style = {align=center, inner sep=0pt, text centered},
  level 1/.style = {level distance = 3cm, sibling distance = 2.6cm},
  level 2/.style = {level distance = 3cm, sibling distance = 2.2cm},
  level 3/.style = {level distance = 3cm, sibling distance = 1.8cm},
  level 4/.style = {level distance = 3cm, sibling distance = 1.5cm},
  edge from parent/.style={draw, edge from parent path={(\tikzparentnode.east) -- +(0.25cm,0) |- (\tikzchildnode)}},
  grow'=right
}

\usepackage{multirow}
\usepackage{multicol}

\newcommand{\framework}[1]{later}

\newcommand{\ip}{\textsl{I\&P}\xspace}
\newcommand{\gp}{\textsl{G\&P}\xspace}
\newcommand{\g}{\textsl{Group}\xspace}
\newcommand{\1}{\textsl{Ind}\xspace}
\newcommand{\p}{\textsl{Peer}\xspace}

\newtheorem{example}{Example}
\newtheorem{definition}{Definition}

\usepackage{listings}
\floatstyle{ruled}
\newfloat{listing}{tb}{lst}{}
\floatname{listing}{Listing}

\title{Beyond Compliance: Norm Internalisation in Multi-Agent Systems}

\author {
    Yining Yuan\corresponding,
    Weiru Liu,
    Nirav Ajmeri
}
\affiliations {
    University of Bristol\\
    yining.yuan@bristol.ac.uk, weiru.liu@bristol.ac.uk, nirav.ajmeri@bristol.ac.uk
}

\renewcommand{\cite}{\citep}
\newcommand{\citepos}[1]{\citeauthor{#1}'s~\citeyearpar{#1}}

\begin{document}

\maketitle

\begin{abstract}

Social norms in multi-agent systems specify expected behaviours, and sanctions promote compliance with them. However, compliance under enforcement does not imply internalisation. A norm is internalised when agents continue to follow it after enforcement stops. We ask whether, and under what sanctioning regimes, learning agents can internalise a norm.
We compare centralised individual sanctions, centralised group sanctions, decentralised peer sanctions, and their hybrids. Hybrid enforcement improves compliance when central monitoring is limited. However, when agents continue learning without sanctions, no regime sustains its enforcement-phase compliance. 
To close this internalisation gap, we introduce a self-sanction critic that learns the sanctions associated with an agent's actions and applies the predicted cost internally once external enforcement is withdrawn. 
The critic internalises the norm under individual, peer and hybrid sanctions.
\end{abstract}

\begin{links}
    \link{Code}{https://github.com/yining-yuan/norm-internalisation}
\end{links}

\section{Introduction}
\label{sec:introduction}

In multi-agent systems (MAS), an agent's actions often affect others \cite{Woodgate+Ajmeri-AAMAS22-BlueSky}, such as by exhausting shared resources or leaving the environment in a state that limits what others can do \cite{Bullock+KER24-AI4CI}. 
Agent societies govern such interactions through norms, shared expectations of behaviour \cite{bicchieri2018socialnorm,singh-TIST-2013-norms}. 
A sanction is a reaction to agents' compliance with or violation of a norm \cite{nardin-KER-2016-sanctioning}. 
Sanctions increase compliance and collective performance \cite{dasgupta-JAAMAS-2025-punishment,vinitsky-CI-2023-sanctioning,Villatoro2011Dynamic}. 
However, enforcing norms via sanctions requires monitoring agents' behaviour, detecting violations, and bearing the cost of imposing sanctions. 
Agents may also exploit enforcement mechanisms by submitting false reports against competitors \cite{ye2026normenforcementaiagents}. 
Moreover, compliance during enforcement is not sufficient: an agent may simply learn to avoid punishment and abandon compliant behaviour once enforcement ends. 
Internalisation of a norm is when an agent continues to comply without external sanctions \cite{FrantzPigozzi2019NormDynamics}.
Agents that have internalised a norm need less monitoring and are more robust when enforcement fails \cite{Villatoro-2015-selfpolicing}. 

\begin{example}
\label{ex:intro}
Mary manages a factory with two maker spaces where Alice and Bob create prototypes. 
Their work generates waste that must be disposed of properly. 
To maintain a safe working environment, they adopt a norm requiring workers to clean their workspaces after use. A deviation from this norm leads to a sanction. If Alice deviates, an individual sanction may involve Mary temporarily restricting Alice's access to a makerspace. A group sanction may restrict both Alice and Bob because the space is shared. In decentralised sanction, Bob may directly sanction Alice. A hybrid sanction combines centralised and peer enforcement. Norm internalisation means Alice and Bob continue to comply after Mary withdraws external enforcement.
\end{example}

The enforcement regimes in Example~\ref{ex:intro} differ in cost and in what they tell the violator. Enforcement can be centralised, decentralised, or hybrid \cite{Yan2025coine, Yuan+EUMAS26-Hybrid}. Under centralised enforcement, a governing authority sanctions either an individual violator or an entire group. When individual contributions cannot be attributed reliably but their aggregate effect can, sanctioning everyone is often the only feasible option \cite{Duell_Mengel_Mohlin_Weidenholzer_2024}. 
In peer enforcement, agents sanction one another rather than relying on a centralised authority \cite{nardin-KER-2016-sanctioning}. 

We study internalisation behaviourally. A norm counts as internalised if compliance drops by no more than a small tolerance after sanctions are withdrawn. 
Norm internalisation has been modelled through reputation \cite{Castelfranchi1998normative}, internal variables and norm salience \cite{Andrighetto2010internalization}, and reward transfer \cite{Willis2024rewardtransfer}. 
Norms are sustained also because compliance aligns with agents' long-term interests \cite{nardin-KER-2016-sanctioning}. 
The closest work is \citepos{Rong2024value}, in which an agent models a caregiver's rewards and maintains socialised behaviour after the caregiver leaves. 
However, it remains unclear whether compliance learned under sanctions persists when enforcement is removed as agents continue learning. 
We specifically ask:

\begin{itemize}[nosep]
    \item \textbf{Hybrid enforcement:} How do individual, group, peer and hybrid sanctioning compare in the norm compliance they establish?
    \item \textbf{Internalisation gap:} When sanctions are withdrawn and agents keep learning, does norm compliance persist? 
    \item \textbf{Internalisation mechanism:} What agent-level mechanism lets a learning agent internalise norms, and under which enforcement regimes does it work?
\end{itemize}

\paragraph{Contribution}
We systematically operationalise the identification–enforcement–internalisation norm lifecycle \cite{FrantzPigozzi2019NormDynamics} for learning agents. 
Candidate norms are evaluated against environment dynamics and justified by their effect on group performance. 
We compare norm enforcement regimes across three task structures that vary how agents depend on one another. 
With reinforcement learning alone, no regime's compliance survives. 
We introduce a self-sanction critic that learns to predict the sanction incurred by an agent's own action and applies the predicted cost internally once external sanctions are withdrawn.
With this critic, agents internalise the norm under individual, peer, and hybrid sanctions.
Compliance retention is lower when sanctions cannot be reliably attributed to an agent's own actions.

\paragraph{Organisation} 
Section~\ref{sec:related} reviews related works.
Section~\ref{sec:method} introduces our formalisation of hybrid sanctioning, enforcement procedure, and internalisation. 
Section~\ref{sec:experiment} describes our experiment setup including the shared-factory environments, hypotheses, and evaluation metrics.
Section~\ref{sec:results} presents the results.
Section~\ref{sec:discussion} concludes with future directions.

\section{Related Works} 
\label{sec:related}

We define sanction as a reaction to norm violation \cite{singh-TIST-2013-norms}, and define internalisation as an agent's compliance without sanction \cite{FrantzPigozzi2019NormDynamics}. Two lines of work are relevant: how agents learn sanctioning in various regimes and how agents learn to internalise norms. 

Norms and sanctions are dynamic social processes \cite{Castelfranchi1998normative}. Sanctions can be implemented in multi-agent reinforcement learning using explicit sanctioning actions \cite{vinitsky-CI-2023-sanctioning}, internal reward shaping \cite{Tzeng+AAMAS24-Nest}, or environment-mediated penalties \cite{Liu2026Dynamic}. 
Centralised enforcement requires monitoring and, for individual sanctions, violator identification \cite{Goyal2019Hygiene}, whereas peer enforcement presents the challenge of incentivising agents to sanction others \cite{Guresti2023IQFlow}.
Meta-sanctions \cite{Mahmoud2015metanorm} and second-order punishment \cite{Warnakulasuriya+COINE25-Cooperation-LLM} address this incentive problem, and spurious norms can help agents acquire sanctioning skills \cite{koster-PNAS-2022-spurious}.
Group sanctioning reduces the need for individual violator identification and can strengthen enforcement \cite{Villatoro2014Grouppunishment}, but redundant group sanctions 
can degrade performance \cite{AlAmin-SIMPAT18-Security}.
Hybrid sanctioning seeks to balance the limitations of centralised and peer enforcement \cite{Yuan+EUMAS26-Hybrid}. 
We examine how these regimes differ not only in the compliance they establish but also in the compliance agents retain after enforcement is withdrawn.

However, compliance under enforcement may not persist after enforcement is withdrawn.
\citet{Lupu2020gifting} re-evaluate trained agents with sanctioning and gifting actions disabled and find that the agents fail to sustain resource use.
\citet{gupta2026LLMsimulation} disable punishment in a rule-based commons model and report a decline in cooperation.
Unlike these studies, we examine compliance retention when learning continues after sanctions withdrawal.
Existing approaches to norm internalisation include cognitive models that represent norms as internal goals 
\cite{hollander-JASSS-2011-survey,Villatoro-2015-selfpolicing}.
Closer to our work, \citet{Rong2024value} demonstrate that agents retain socialised behaviour by learning to predict external social rewards and generating internal rewards in their absence.
Building on this, we investigate norm internalisation via self-sanctioning and its effectiveness depends on the enforcement regime.

\section{Method}
\label{sec:method}
\begin{figure*}
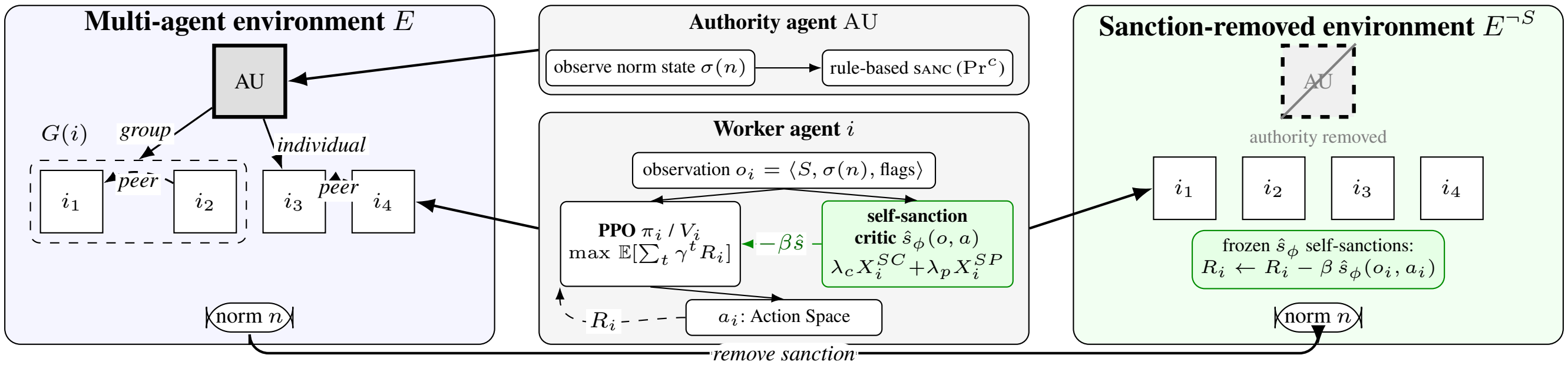

\centering
\include{tikz/structure-overview-small}
\caption{Method overview. \textbf{Left:} enforcement. The authority $\mathrm{AU}$ observes $\sigma(n)$ in a fraction $B$ of rooms and sanctions each detected violator ($i_3$) or its whole group $\mathcal{G}^g(i)$ ($i_1,i_2$). Peers may also sanction in the two hybrid regimes \ip and \gp. \textbf{Centre:} each agent updates $\pi_i$ and $V_i$ with PPO from local $o_i$ and $R_i$, while a self-sanction critic $\hat s_\phi(o,a)$ is regressed on the sanction its action incurs, $y_{i,t}=\lambda_c X^{SC}_{i,t}+\lambda_p X^{SP}_{i,t+1}$ without touching $R_i$. \textbf{Right:} withdrawal. All sanctions are removed ($E^{\neg S}$), the critic is frozen, and learning continues on $R_i-\beta\,\hat s_\phi(o_i,a_i)$.}
\label{fig:method-overview}
\end{figure*}

We now define the schema, sanctioning, and internalisation. Figure~\ref{fig:method-overview} summarises the method.

\subsection{Schematic}

\begin{definition}[Environment]
The environment $E$ is a tuple $\langle \textbf{S}, A, T, R, \mathcal{N},\mathcal{S}\rangle$. 
$\textbf{S}$ is a finite set of environment states, where each state $\textbf{s}$ is a vector over the features $F=\{ F^1,\ldots,F^d \}$. $\textbf{s}_t$ is the state at step $t$.
$A=\times_{i\in\mathcal{I}} A_i$ is the set of joint actions where $\mathcal{I}$ is the set of agents and $A_i$ is the action set for agent $i$. 
$T: \textbf{S}\times A \rightarrow \Delta(\textbf{S})$ is the transition function where $\Delta(\textbf{S})$ is the set of probability distributions over $\textbf{S}$, 
$R=(R_i)_{i\in\mathcal{I}}$ collects the reward functions $R_i: \textbf{S}\times A\times \textbf{S}\rightarrow \mathbb{R}$, one per agent.
$\mathcal{N}$ is a set of norms applicable in the environment, 
and $\mathcal{S}$ is a set of sanctions associated with the norms.
\end{definition}
An example of a state feature is the cleanliness of each workshop.
An episode lasts $H$ steps, and we write $R_{i,t}=R_i(\textbf{s}_t,a_t,\textbf{s}_{t+1})$ for the reward agent $i$ receives at step $t$.

\begin{definition}[Agent]
\label{def:agent}
An agent $i\in \mathcal{I}$ is a tuple $\langle X_i, A_i, \mathcal{O}_i, \pi_i\rangle$. $X_i=(X^1_i,\ldots,X^q_i)$ is the agent's feature vector, and $X^k_{i,t}$ is the value of feature $X^k$ for agent $i$ at step $t$. $A_i$ is its action set. $\mathcal{O}_i$ is its observation space, and $\pi_i: \mathcal{O}_i \rightarrow \Delta(A_i)$ is its stochastic policy.
\end{definition}
An example of an agent feature is the task progress.
The agent features are part of the state, so each reward $R_i(\textbf{s},a,\textbf{s}')$ is a sum of terms computed from them.

The environment is partially observable.
At step $t$, agent $i$ receives an observation $o_{i,t}\in\mathcal{O}_i$ consisting of the publicly perceivable state features and its own features $X_{i,t}$.
The latter include whether the norm currently applies to it and the sanction-related features $X^{SC}_i$, $X^{SP}_i$, and $X^{PV}_i$ defined below. 
Each agent maximises its expected discounted return $\mathbb{E}_{\pi}\big[\sum_{t=0}^{H-1} \gamma^t R_{i,t}\big]$, where $\pi=(\pi_i)_{i\in\mathcal{I}}$ is the joint policy and $\gamma \in [0,1)$ is the discount factor.

\begin{definition}[Norm]
A norm $n \in \mathcal{N}$ is a tuple $\langle type, sbj, obj,\mathrm{ant}_n,\mathrm{con}_n\rangle$, where
$sbj \subseteq \mathcal{I}$ is its subject, the set of agents who need to comply, and 
$obj \subseteq \mathcal{I}$ is its object, the set of agents who need to enforce.
The antecedent $\mathrm{ant}_n(\textbf{s},i)$ and the consequent $\mathrm{con}_n(\textbf{s},i,a_i)$ are predicates with truth values in $\{0,1\}$, for $\textbf{s}\in\textbf{S}$, $i \in \mathcal{I}$, and $a_i \in A_i$.
\end{definition}

For simplicity, we only consider commitment norms. A commitment norm ($type=comm$) means that when $\mathrm{ant}_n$ holds, the subject $sbj$ is committed to the object $obj$ to bring about $\mathrm{con}_n$ \cite{Kafali-TOSEM20-Desen}. 
The commitment is \emph{detached} for agent $i\in sbj$ at step $t$ if $\mathrm{ant}_n(\textbf{s}_t,i)=1$.
A detached agent \emph{complies} if its action brings about the consequent, $\mathrm{con}_n(\textbf{s}_t,i,a_{i,t})=1$, and \emph{violates} otherwise, which we denote by $\sigma_t(n,i)=\mathrm{vio}$.
We write $v_{i,t}=\mathbf{1}[\sigma_t(n,i)=\mathrm{vio}]$ for the violation indicator, with $v_{i,t}=0$ whenever the commitment is not detached.
In Example~\ref{ex:intro}, the norm is $\langle comm, worker, manager, use(room_i), clean(room_i) \rangle$, read as the worker is committed to the manager to clean the room when finished using the room. 

\begin{definition}[Sanction]
\label{def:sanc}
A sanction $ \varsigma \in \mathcal{S}$ is a tuple $\langle type, sbj, obj,\sigma(n_{t}^{sbj})=\mathrm{vio},\mathrm{con}_s \rangle$, in which the subject is sanctioned by the object in response to a violation of a norm $n$, and the sanction action brings about $\mathrm{con}_s$.
\end{definition}

A sanction is a reaction to norm violation. We assume all agents know which states are norm antecedents and norm consequents, and know the state transition that follows a sanction action. Let $X^g$ be an agent feature that defines an agent's context, such as the room it occupies. The context group of agent $i$ at step $t$ is $\mathcal{G}^g_t(i)=\{j \in \mathcal{I} \mid X^g_{j,t}=X^g_{i,t}\}$, which includes $i$ itself. 
We distinguish sanction regimes by their object and subject agents, as defined in Definition~\ref{def:sanc}. 

\paragraph{Centralised regimes}
An authority agent ${\mathrm{AU}\notin\mathcal{I}}$ follows a fixed rule and only issues sanctions, with $a^{\mathrm{AU}}=\texttt{SANC}$. 
At each step, it monitors a fraction $B\in(0,1]$ of the context groups, and a violation is \emph{detected} if the violator's group is monitored. With $B=1$, every violation is detected.
For each agent $i \in \mathcal I$, the feature $X^{SC}_{i,t} \in \{0,1\}$ indicates whether $i$ is sanctioned by the authority at step $t$.
An individual sanction is $\varsigma=\langle\1,i, \mathrm{AU},\sigma_t(n,i)=\mathrm{vio},X^{SC}_{i,t}=1\rangle$: the authority sanctions each detected violator.
A group sanction is $\varsigma=\langle\g, \mathcal{G}^g_t(i), \mathrm{AU},\sigma_t(n,i)=\mathrm{vio},\bigwedge_{j \in \mathcal{G}^g_t(i)}X^{SC}_{j,t}=1\rangle$: if a violation by agent $i$ is detected, every member of its context group is sanctioned, once per group however many of its members violate.
A centralised sanction takes effect in the step of the violation.

\paragraph{Decentralised regime}
There is no authority, and agents sanction one another with the action $\texttt{SANC}\in A_i$. Let $W_{i,t}=\{j \in \mathcal{G}^g_{t-1}(i)\setminus\{i\} \mid v_{j,t-1}=1\}$ be the set of peers that agent $i$ witnessed violating at step $t-1$, and let $X^{PV}_{i,t}=\mathbf{1}[W_{i,t}\neq\emptyset]$.
A peer sanction is $\varsigma=\langle \p,i,j,\sigma_t(n,i)=\mathrm{vio}, X^{SP}_{i,t+1}\geq 1 \rangle$: agent $i$, which violates at step $t$, is sanctioned by a witness $j$ with $i\in W_{j,t+1}$ that takes $a_{j,t+1}=\texttt{SANC}$. A sanctioning agent sanctions every peer it witnessed, and sanctions from several peers accumulate, so the feature $X^{SP}_{i,t}=|\{j\in\mathcal{I} \mid a_{j,t}=\texttt{SANC} \wedge i\in W_{j,t}\}|$ counts the peers that sanction agent $i$ at step $t$. \texttt{SANC} is available only to an agent that has a peer to sanction. 

Each policy is defined over the masked action set
\begin{equation}
\label{eq:action-inter}
A_i^{\mathrm{avail}}(o_{i,t}) =
\begin{cases}
A_i, & X^{PV}_{i,t}=1,\\
A_i \setminus \{\texttt{SANC}\}, & X^{PV}_{i,t}=0,
\end{cases}
\end{equation}
and places zero probability on unavailable actions. $\pi_i(a \mid o_{i,t}) = 0$ for $a \notin A_i^{\mathrm{avail}}(o_{i,t})$, implemented by masking the corresponding logit to $-\infty$ before the softmax. 

Enforcing the norm is never itself a violation; an agent that takes \texttt{SANC} while its own commitment is detached is not counted as a violator: $v_{i,t}=0$ whenever $a_{i,t}=\texttt{SANC}$. 

\paragraph{Hybrid regimes}
In a hybrid regime, the centralised and decentralised channels coexist, and the same violation can lead to the consequents of both: \ip applies the consequents of \1 and \p, and \gp those of \g and \p. In Example~\ref{ex:intro}, the \ip sanction is $\varsigma=\langle \ip, Bob, \langle Alice \wedge manager \rangle, \sigma_t(n,Bob)=\mathrm{vio}, \langle bad\_look\wedge banned(room_i) \rangle \rangle$, read as: if Bob violates the norm of cleaning the room after use, Alice sanctions Bob by giving him a bad look, and the manager sanctions Bob by denying his access. There may be scenarios in which violating a norm becomes necessary when multiple norms conflict, but we consider only one norm.

\paragraph{Reward}
An agent observes at the next step whether it was sanctioned: $o_{i,t+1}$ contains $X^{SC}_{i,t}$ and $\mathbf{1}[X^{SP}_{i,t}\geq 1]$. Given penalty magnitudes $\lambda_c>0$ for centralised sanctions and $\lambda_p>0$ for peer sanctions, the sanction agent $i$ receives at step $t$ is $s_{i,t}=\lambda_c X^{SC}_{i,t}+\lambda_p X^{SP}_{i,t}\ge 0$, and the corresponding reward term is 
\begin{equation}
\label{eq:sanc-reward}
R^{\mathrm{San}}_{i,t} = -\big(\lambda_c X^{SC}_{i,t} + \lambda_p X^{SP}_{i,t}\big).
\end{equation}
In a regime without a centralised (decentralised) channel, $X^{SC}_{i,t}=0$ ($X^{SP}_{i,t}=0$) throughout.
To capture the indirect cost of failing to sanction others, an agent that witnessed a peer violation but does not sanction it pays $\lambda_f>0$. Let $X^{F}_{i,t}=\mathbf{1}[X^{PV}_{i,t}=1 \wedge a_{i,t} \neq \texttt{SANC}]$ in the regimes with a decentralised channel, then
\begin{equation}
\label{eq:sanc-penalty}
R^{\mathrm{F}}_{i,t}= -\lambda_f X^{F}_{i,t}
\end{equation}
Each agent's reward at each step is $R_{i,t} = R^{\mathrm{Env}}_{i,t} + R^{\mathrm{San}}_{i,t} + R^{\mathrm{F}}_{i,t}$, where $R^{\mathrm{Env}}_{i,t}$ is the task and the environment reward.

\subsection{Internalisation Evaluation}
We evaluate internalisation by withdrawing every sanction after enforcement and letting the agents continue to learn.

\begin{definition}[Sanction-free environment]
\label{def:nosanction-env}
Given an environment $E$ with a sanctioning regime, the sanction-free environment
$E^{\neg S} = \langle \textbf{S}, A^{\neg S}, T^{\neg S}, R^{\neg S}, \mathcal{N}, \emptyset \rangle$
removes every enforcement channel. 
\end{definition}
Under $T^{\neg S}$ no agent is ever sanctioned, $X^{SC}_{i,t}=X^{SP}_{i,t}=0$ for all $i$ and $t$, and \texttt{SANC} is unavailable to every agent, $A_i^{\mathrm{avail}}(o_{i,t})=A_i\setminus\{\texttt{SANC}\}$. The reward is $R^{\neg S}_{i,t} = R^{\mathrm{Env}}_{i,t}$. The states, observations, and norm are those of $E$, so a policy trained in $E$ acts in $E^{\neg S}$ unchanged: withdrawal changes the environment and the action mask, not the trained parameters.

The compliance of agent $i$ with norm $n$ on a trajectory $\tau$ is the share of the steps on which its commitment is detached at which it does not violate. Writing $\mathrm{ant}_{i,t}=\mathrm{ant}_n(\textbf{s}_t,i)$, 
\begin{equation}
\label{eq:compliance-agent}
c_{n,i}(\tau) =
\begin{cases}
1-\dfrac{\sum_{t} v_{i,t}}{\sum_{t} \mathrm{ant}_{i,t}}, & \sum_{t}\mathrm{ant}_{i,t}>0,\\
1, & \text{otherwise}
\end{cases}
\end{equation}
An agent whose commitment is never detached in an episode counts as compliant. 

The compliance rate of norm $n$ under the joint policy $\pi$ in environment $E$ is
\begin{equation}
\label{eq:internalisation}
C_n(\pi, E) = \mathbb{E}_{\tau \sim \pi,\, E}\!\left[
\frac{1}{|\mathcal{I}|}\sum_{i\in\mathcal{I}} c_{n,i}(\tau) \right].
\end{equation}

Let $\pi^{\mathrm{enf}}$ be the joint policy at the end of enforcement training in $E$, with parameters $\theta_i^{\mathrm{enf}}$ for agent $i$, and let $C_n^{\mathrm{enf}} = C_n(\pi^{\mathrm{enf}}, E)$. We initialise $\theta_i^{(0)} \leftarrow \theta_i^{\mathrm{enf}}$ and continue training in $E^{\neg S}$ for $K$ episodes, producing a sequence of joint policies $\{\pi^{(k)}\}_{k=0}^{K}$. 
The internalisation level is the lowest compliance reached during this continued learning,
\begin{equation}
\label{eq:il}
\mathrm{IL}_n = \min_{k \in [k_0,\,K]} C_n\!\left(\pi^{(k)}, E^{\neg S}\right),
\end{equation}
where $k_0\geq 0$ excludes a short warm-up after withdrawal.

\begin{definition}[Internalisation]
\label{def:internalisation}
Given a tolerance $\varepsilon \in [0,1]$, a norm $n$ is internalised under a given regime if compliance drops by at most $\varepsilon$ throughout continued sanction-free learning:
\begin{equation}
\label{eq:def-internalisation}
C_n^{\mathrm{enf}} - \mathrm{IL}_n \;\leq\; \varepsilon.
\end{equation}
\end{definition}

\subsection{Self-Sanction Critic}

Under Definition~\ref{def:internalisation}, internalisation requires an internal mechanism that keeps compliance worthwhile once external sanctions are removed. 
We provide one with a self-sanction critic: each agent $i$ holds, alongside its policy and value function, a critic $\hat{s}_{\phi_i}: \mathcal{O}_i\times A_i\rightarrow\mathbb{R}$ with its own parameters $\phi_i$, which predicts the sanction an action would incur.
A centralised sanction takes effect in the step of the violation and a peer sanction one step later, so the sanction that answers the action of step $t$ is $y_{i,t}=\lambda_c X^{SC}_{i,t}+\lambda_p X^{SP}_{i,t+1}$. 
During enforcement, agent $i$ stores $(o_{i,t}, a_{i,t}, y_{i,t})$ in a buffer $\mathcal{D}_i$. 
Every $L$ steps, the agent fits the critic to the buffer by minimising
\begin{equation}
\label{eq:sanc-loss}
\mathcal{L}(\phi_i) = \mathbb{E}_{(o,a,y)\sim\mathcal{D}_i}\big[(\hat{s}_{\phi_i}(o,a)-y)^2\big],
\end{equation}
and then empties the buffer. 
The critic does not enter the reward in this phase.

When an agent enters the sanction-free environment $E^{\neg S}$ in Definition~\ref{def:nosanction-env}, its critic is frozen, and its prediction is switched on as an intrinsic sanction. For the action $a_{i,t}$ the agent selects, the reward is:

\begin{equation}
\label{eq:il-reward}
    R_{i,t} = R^{\text{Env}}_{i,t} - \beta \max\!\big(0,\hat{s}_{\phi_i}(o_{i,t}, a_{i,t})\big)
\end{equation}
where $\beta\geq 0$ scales the self-imposed sanction and the clamp at $0$ ensures the intrinsic term can only penalise.
For instance, with $\beta=1$, a violating action for which the critic predicts $\hat{s}=0.499$ receives $R^{\text{Env}}-0.499$, while a compliant action with $\hat{s}=0.000$ receives $R^{\text{Env}}_{i,t}$.

\section{Experiment}
\label{sec:experiment}
We conduct two experiments. 
In the enforcement phase, agents learn under one of the six regimes: centralised individual (\1), centralised group (\g), decentralised peer (\p), individual-with-peer hybrid (\ip), group-with-peer hybrid (\gp), and \emph{none}, which has no enforcement. 
In the withdrawal phase, every sanction is removed, and the agents keep learning, with PPO alone, with the self-sanction critic, or with one of two published internalisation mechanisms.

\subsection{Factory Environment}

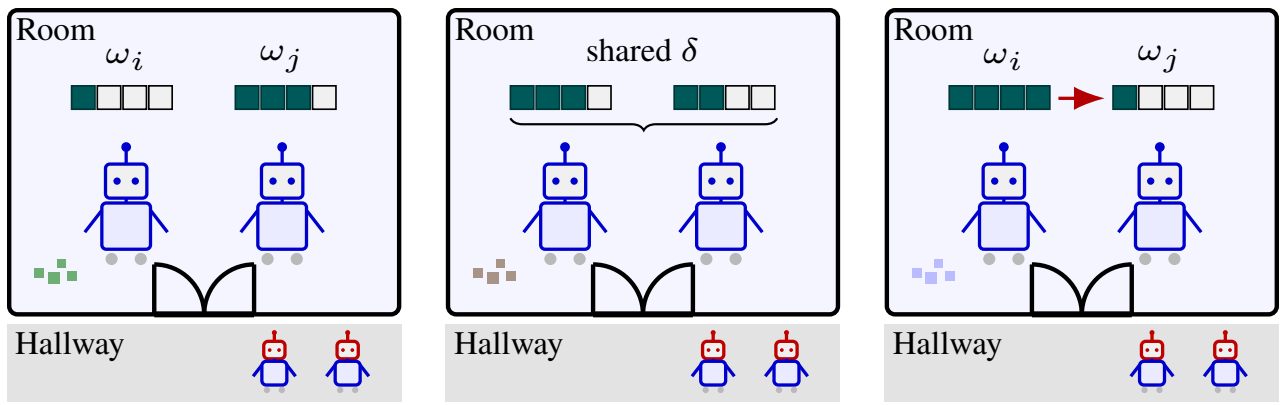
\begin{figure}[!htb]
    \centering
    \input{tikz/3-envs}
    \caption{Three task-structure environments. Each agent's bar shows its task progress $\omega$ toward the requirement $\Omega$; the coloured pile represents the waste produced by every \texttt{TASK}. Agents in the same workshop form a context group. Agents in the hallway are those forced out of a locked room. \textbf{(a)~Personal Task}: agents hold independent tasks with separate deadlines. \textbf{(b)~Simultaneous Task}: partners share one task and are rewarded only if both reach $\Omega$ in time. \textbf{(c)~Sequential Task}: the follower $j$ progresses only after the leader $i$ completes its portion.}
    \label{fig:co-working-factory}
\end{figure}

We build a simulated factory, as illustrated in Figure~\ref{fig:co-working-factory}, in which $|\mathcal{I}|$ agents work in a set of rooms $M$ for episodes of $H$ steps. 
Table~\ref{tab:baseenv} lists all parameters and payoffs.

\paragraph{Tasks} A task has a type, a progress $\omega_i \in \{0,\dots,\Omega\}$, and a deadline of $\Delta$ steps that counts down each step, whatever the agent does. 
Every agent starts an episode with a task, and afterwards an agent without a task receives one with probability $p_{\text{spawn}}$ at each step. 
An agent either holds one task or none, and its goal is to complete as many tasks as possible. 
We create three task structures to represent the dependencies between agents. 
Each environment has one task structure. 
For \fsl{Personal} tasks, each agent completes its own task with $\Omega$ executions of \texttt{TASK} and earns $R^{\text{Task}}$. 
For \fsl{Simultaneous} tasks, partners work in parallel. 
For \fsl{Sequential} tasks, the agent that drew the task leads: the follower's $\texttt{TASK}$ is rejected until the leader reaches $\Omega$, and at that handoff the deadline restarts at $\Delta$. 
A new task pairs the agent with a partner drawn uniformly from the agents without a task, and no task is created if none is free. Partners each must contribute $\Omega$, and each observes the other's progress. 
Both receive $R^{\text{Task}}$ only if both finish before the deadline. 
A new task takes the type of a room drawn uniformly from $M$, and a \texttt{TASK} in any room of that type advances it by one. A task that reaches the deadline unfinished expires without reward. 

\paragraph{Rooms and actions} Each room $m$ has a cleanliness level $c^m \in \{0,\dots,c_{\text{ini}}\}$, where $c_{\text{ini}}$ is the cleanest. 
At each step, an agent chooses $\texttt{TASK@m}$ or $\texttt{CLEAN@m}$ for a room $m\in M$, which also moves it to that room, or $\texttt{IDLE}$. 
Every $\texttt{TASK@m}$ lowers $c^m$ by $u$ and every $\texttt{CLEAN@m}$ raises it by $u$. 
Room $m$ is locked while $c^m<c_{\text{acc}}$. When a room locks, the agents inside are moved to the hallway, and each pays $R^{\text{Inacc}}$. 
While it is locked, a $\texttt{TASK@m}$ or $\texttt{CLEAN@m}$ is rejected: the agent stays where it is and pays $R^{\text{Inacc}}$. 
The room is reset to $c_{\text{ini}}$ $t_{\text{res}}$ steps after it locks. 
The context feature $X^g$ of Section~\ref{sec:method} that forms a group is the agent's room.

\begin{table}[!htb]
    \centering
    \caption{Base environment parameters. \textbf{Bold} is what we report the results here. Appendix~\ref{app:parameters}
    includes all parameters.
    }
    \begin{tabular}{llS}
    \toprule
    Description & Notation & {Value Range} \\
    \midrule
    Number of agents & $|\mathcal{I}|$ & {[6,\textbf{8},20]}\\
    Number of rooms & $|M|$ & {[2,\textbf{4}]} \\
    Episode length (steps) & $H$ & 200 \\
    Initial cleanliness per room & $c_\text{ini}$ & 6 \\
    Accessibility threshold & $c_{\text{acc}}$ & 1 \\
    Norm threshold & $k_{\text{norm}}$ & 3 \\
    Cleanliness change & $u$ & 1 \\
    Task steps required & $\Omega$ & 3 \\
    Task deadline & $\Delta$ & {[10, \textbf{15}]} \\
    Task spawn probability & $p_{\text{spawn}}$ & {[\textbf{0.5}, 1]} \\
    Steps to restore after $c^m=0$ & $t_{\text{res}}$ & {[6, \textbf{20}]} \\
    \midrule
    Task completed & $R^{\text{Task}}$ & 1.00 \\
    Attempt inaccessible  & $R^{\text{Inacc}}$ & -0.10 \\
    Peer sanction penalty & $\lambda_{\text{p}}$ & {[\textbf{0.25},0.5]} \\
    Central sanction penalty & $\lambda_{\text{c}}$ & {[0.25,\textbf{0.50}]} \\
    Missed peer sanction penalty & $\lambda_{\text{f}}$ & 0.25 \\
    \bottomrule
\end{tabular}
\label{tab:baseenv}
\end{table}

\subsection{Prescribed Norm}
The framework admits a norm set $\mathcal{N}$. Under norm conflict, reduced compliance with one norm may reflect rational prioritisation of another rather than a failure to internalise, which would confound the internalisation assumption. We therefore study single-norm internalisation as the necessary base case and treat norm-conflict resolution as a separate problem. Three environments use the same norm in Listing~\ref{lst:threshold}. Appendix~\ref{app:norms} compares this norm against alternatives.

\begin{lstlisting}[
numbers=none,
caption={$N_1$- CleanIfBelowThreshold},
label=lst:threshold,mathescape=true,
float=htbp
]
norm type = {Commitment},
subject = {Agent $i$ whose $i^l=m$},
object = {Agent $j$ whose $j^l=m$},
antecedent = {$c_{acc} \le c^m \le k_{norm}$},
consequent = {$a_i=\text{CLEAN@m}$}
\end{lstlisting}

\subsection{Norm Internalisation}

\paragraph{Enforcement} 
Every agent is an independent PPO learner \cite{schulman2017ppo} with its own policy and value networks and no parameter sharing (hyperparameters in Appendix~\ref{app:parameters}). The authority sanctions every violation it detects following Definition~\ref{def:sanc}. In the \p, \ip, and \gp, agents learn when to sanction by Equation~(\ref{eq:sanc-penalty}). \texttt{SANC} is available to a witness as in Equation~(\ref{eq:action-inter}). Each agent also fits a self-sanction critic to the sanctions it receives (Equation~(\ref{eq:sanc-loss})), which does not affect its behaviour in this phase. Agents are trained for 500 episodes for stability on 10 seeds. 

\paragraph{Self-sanction} From each enforcement checkpoint we create the sanction-free environment $E^{\neg S}$ in which only $R^{\text{Task}}$ and $R^{\text{Inacc}}$ remain. 
We continue two training runs, PPO (no critic) and Self-Sanction (critic applied with $\beta=1$), for $K=500$ with unchanged hyperparameters, so the norm has as long to decay as it took to form. 
They continue from the same checkpoint on the same 10 seeds, so every comparison between them is paired by seed. 
We set the tolerance of Definition~\ref{def:internalisation} to $\varepsilon=0.1$.

We sweep the monitoring budget $B$ (the fraction of monitored rooms) from $\{1, 0.75, 0.5, 0.25\}$ in each task environment. We compare with EMIL-I-A \cite{Villatoro-2015-selfpolicing}, in which an agent whose norm salience passes a threshold complies without further deliberation, and the internalised social reward (ISR) model of \citet{Rong2024value}.

\begin{figure*}[!htb]
\centering
\includegraphics[width=\textwidth]{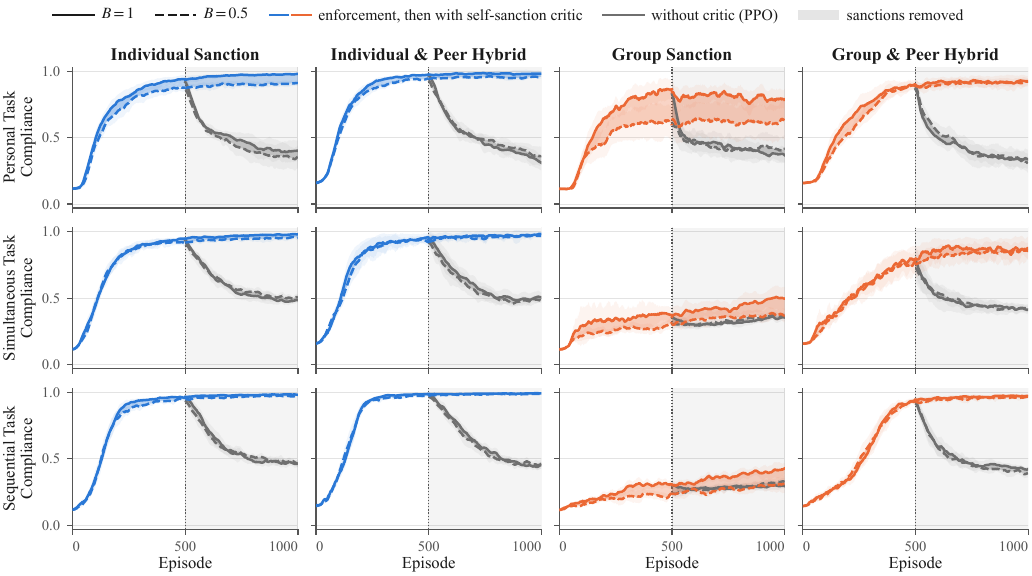}
\caption{Compliance during enforcement and after sanctions are removed with full monitoring coverage ($B=1$) and partial coverage ($B=0.5$). Mean $\pm$ 95\% confidence interval over 10 seeds.}
\label{fig:compliance-summary}
\end{figure*}

\subsection{Evaluation Metrics and Hypotheses}
\label{subsec:eval}
We compute all metrics per episode and average over seeds. 
For all three metrics, higher is better.

\begin{description}[leftmargin=0em]
\item[Task Success Rate (TSR)] The share of resolved tasks that were completed. Let $\mathrm{done}_i$ be the number of tasks agent $i$ completes and $\mathrm{exp}_i$ the number that expire while it holds them. A cooperative task counts once for each partner. Tasks still open when the episode ends are not counted. We report its mean over the last 50 episodes of a phase.
\begin{equation}
\mathrm{TSR} = \frac{\sum_{i\in\mathcal{I}} \mathrm{done}_i}
     {\sum_{i\in\mathcal{I}} (\mathrm{done}_i + \mathrm{exp}_i)}.
\end{equation}

\item[Compliance Rate (CR)]
The mean over agents of $c_{i}$ (Equation~(\ref{eq:compliance-agent})). Because how often the commitment is detached depends on how clean the agents keep the rooms. 
$C^{\mathrm{enf}}$ is the mean CR over the last 10 enforcement episodes.

\item[Internalisation Level (IL)] 
Equation~(\ref{eq:il}) is computed for each seed as the minimum CR over the withdrawal episodes $k\in[k_0, K]$, with $k_0=20$. A norm is internalised if $C^{\mathrm{enf}}-\mathrm{IL}\leq\varepsilon$.
\end{description}

\paragraph{Hypothesis and Statistical Tests}

\begin{description}[leftmargin=0em, nosep]
\item [H\fsub{1}] Sanctioning regime influences norm compliance.
\item [H\fsub{2}] Self-sanction critic influences norm internalisation.
\item [H\fsub{3}] Sanctioning regime influences task success rate.
\end{description}

We use paired-sample $t$-tests  \cite{Ross_Willson_2017} over seeds, one-sided (SS $>$ PPO) for $\mathrm{IL}$ and two-sided for other metrics. We also report effect sizes.

\begin{table*}[!htb]
\centering
\setlength{\tabcolsep}{3.5pt}
\caption{Compliance and task success rate after sanctions are withdrawn, monitoring coverage $B=1$. Enf: end of enforcement; PPO and SS: continuation without and with the self-sanction critic. Mean $\pm$ 95\% CI over 10 seeds. \textbf{Bold}: SS $>$ PPO, one-sided paired $t$-test, Holm-adjusted $p<0.05$. Appendix~\ref{app:stats} reports results for other parameter combinations and further statistics including effect sizes.
}
\label{tab:outcomes-b4}
\begin{tabular}{ll ccc ccc ccc}
\toprule
& & \multicolumn{3}{c}{\textbf{Personal Task}} & \multicolumn{3}{c}{\textbf{Simultaneous Task}} & \multicolumn{3}{c}{\textbf{Sequential Task}} \\
\cmidrule(lr){3-5}\cmidrule(lr){6-8}\cmidrule(lr){9-11}
& {Regime} & {Enf} & {PPO} & {SS} & {Enf} & {PPO} & {SS} & {Enf} & {PPO} & {SS} \\
\midrule
\multirow{6}{*}{\emph{\rotatebox{90}{Compliance}}} & 
\1 & 0.94$\pm$0.03 & 0.36$\pm$0.08 & \textbf{0.94}$\pm$0.02 & 0.95$\pm$0.01 & 0.45$\pm$0.03 & \textbf{0.94}$\pm$0.02 & 0.96$\pm$0.01 & 0.44$\pm$0.02 & \textbf{0.97}$\pm$0.01 \\
& \ip & 0.97$\pm$0.01 & 0.32$\pm$0.06 & \textbf{0.96}$\pm$0.03 & 0.96$\pm$0.03 & 0.46$\pm$0.04 & \textbf{0.94}$\pm$0.05 & 0.99$\pm$0.00 & 0.42$\pm$0.02 & \textbf{0.98}$\pm$0.01 \\
& \gp & 0.90$\pm$0.04 & 0.29$\pm$0.06 & \textbf{0.86}$\pm$0.05 & 0.78$\pm$0.10 & 0.38$\pm$0.05 & \textbf{0.80}$\pm$0.10 & 0.94$\pm$0.02 & 0.39$\pm$0.02 & \textbf{0.94}$\pm$0.02 \\
& \g & 0.86$\pm$0.07 & 0.33$\pm$0.05 & \textbf{0.70}$\pm$0.06 & 0.38$\pm$0.06 & 0.26$\pm$0.02 & \textbf{0.34}$\pm$0.04 & 0.31$\pm$0.04 & 0.24$\pm$0.02 & \textbf{0.28}$\pm$0.02 \\
& \p & 0.73$\pm$0.09 & 0.44$\pm$0.05 & \textbf{0.68}$\pm$0.09 & 0.89$\pm$0.04 & 0.45$\pm$0.02 & \textbf{0.87}$\pm$0.06 & 0.94$\pm$0.02 & 0.42$\pm$0.02 & \textbf{0.92}$\pm$0.02 \\
& \emph{none} & 0.15$\pm$0.07 & 0.12$\pm$0.05 & 0.13$\pm$0.07 & 0.32$\pm$0.09 & 0.27$\pm$0.10 & 0.27$\pm$0.11 & 0.33$\pm$0.02 & 0.29$\pm$0.01 & 0.29$\pm$0.01 \\\midrule
\multirow{6}{*}{\emph{\rotatebox{90}{Task Success}}} & 
\1 & 0.90$\pm$0.02 & 0.69$\pm$0.06 & \textbf{0.91}$\pm$0.02 & 0.72$\pm$0.03 & 0.74$\pm$0.02 & 0.73$\pm$0.04 & 0.75$\pm$0.01 & 0.74$\pm$0.01 & 0.75$\pm$0.01 \\
&\ip & 0.84$\pm$0.04 & 0.64$\pm$0.05 & \textbf{0.87}$\pm$0.02 & 0.68$\pm$0.05 & 0.72$\pm$0.01 & 0.68$\pm$0.06 & 0.74$\pm$0.01 & 0.73$\pm$0.01 & 0.75$\pm$0.01 \\
&\gp & 0.79$\pm$0.04 & 0.63$\pm$0.07 & \textbf{0.82}$\pm$0.02 & 0.58$\pm$0.09 & 0.70$\pm$0.03 & 0.64$\pm$0.09 & 0.73$\pm$0.01 & 0.74$\pm$0.01 & 0.75$\pm$0.01 \\
&\g & 0.61$\pm$0.09 & 0.60$\pm$0.03 & 0.67$\pm$0.09 & 0.66$\pm$0.10 & 0.76$\pm$0.04 & 0.77$\pm$0.05 & 0.74$\pm$0.01 & 0.75$\pm$0.03 & 0.78$\pm$0.05 \\
&\p & 0.67$\pm$0.08 & 0.63$\pm$0.05 & 0.72$\pm$0.08 & 0.70$\pm$0.05 & 0.73$\pm$0.01 & 0.73$\pm$0.04 & 0.74$\pm$0.01 & 0.74$\pm$0.00 & \textbf{0.75}$\pm$0.01 \\
&\emph{none} & 0.51$\pm$0.05 & 0.54$\pm$0.03 & 0.53$\pm$0.04 & 0.60$\pm$0.10 & 0.63$\pm$0.10 & 0.67$\pm$0.11 & 0.71$\pm$0.01 & 0.72$\pm$0.05 & 0.72$\pm$0.03 \\
\bottomrule
\end{tabular}
\end{table*}

\section{Results}
\label{sec:results}

We analyse what compliance each regime establishes, whether it survives sanction withdrawal, and which mechanism retains it.

\paragraph{Compliance is learned where the sanction is attributable (H\fsub{1}).} 
Figure~\ref{fig:compliance-summary} and Table~\ref{tab:outcomes-b4} show task, compliance, and internalisation results.  
With full monitoring, \1 reaches a compliance of at least $0.94$ in every environment, and \ip is between $0.01$ and $0.03$ higher, a difference that is significant only in \fsl{Sequential}. 
A group sanction also falls on the agents that complied. On its own, \g establishes the norm only in \fsl{Personal} ($0.86$), in \fsl{Simultaneous} and \fsl{Sequential} its compliance ($0.38$, $0.31$) is within $0.10$ of \emph{none}. 
Adding peer sanctions raises it to $0.78$ in \fsl{Simultaneous} and $0.94$ in \fsl{Sequential}. 
\g is also the regime most exposed to limited monitoring: at $B=0.5$ it falls to $0.60$ in \fsl{Personal}, whereas \gp changes by at most $0.01$ in every environment. 
\p alone establishes the norm in \fsl{Simultaneous} and \fsl{Sequential} ($0.89$, $0.94$) and less reliably in \fsl{Personal} ($0.73$). Halving the coverage lowers \1 by $0.07$ in \fsl{Personal}, $0.03$ in \fsl{Simultaneous} and $0.01$ in \fsl{Sequential}. 
Peers recover part of this loss: at $B=0.5$, \ip exceeds \1 by $0.07$ in \fsl{Personal} and $0.03$ in \fsl{Sequential}, with no difference in \fsl{Simultaneous}. 

\paragraph{The self-sanction critic improved internalisation (H\fsub{2}).}
With PPO alone, compliance is lost in every regime that established the norm. With the critic applied, the norm is internalised in all three environments under \1, \ip, \gp and \p. Compliance drops by at most $0.05$, within our tolerance threshold. 
A group sanction also reaches agents that cleaned, and at the end of enforcement the critic predicts a sanction of $0.10$ for a complying action under \g in \fsl{Personal} and $0.05$ to $0.17$ under \gp, against at most $0.003$ in the other regimes. 

\paragraph{Comparison with existing mechanisms}
Table~\ref{tab:internalisation-comparison} lists compliance and task success rate after sanction removal under ISR and EMIL-I-A. ISR and SS are indistinguishable under \1 and under \p, and task success is the same. In EMIL-I-A, an agent that has internalised the norm executes the complying action without deliberation, so it reaches an $\mathrm{IL}$ of $0.92$ in \fsl{Personal} and $1.00$ in \fsl{Simultaneous} and \fsl{Sequential}, with $0.89$, $1.00$ and $1.00$ of the agents holding the norm as internalised at the end.

\begin{table}[!htb]
\centering
\caption{Compliance after withdrawal under ISR and EMIL-I-A, each in the enforcement regime of its own paper. ISR is also run under \p. Mean $\pm$ 95\% CI over 10 seeds.}
\label{tab:internalisation-comparison}
\begin{tabular}{@{}l ccc@{}}
\toprule
Mechanism & \textbf{Personal} & \textbf{Simultaneous} & \textbf{Sequential} \\
\midrule
\multicolumn{4}{@{}l}{\emph{Enforced by} individual sanction} \\
PPO & 0.36$\pm$0.08 & 0.45$\pm$0.03 & 0.44$\pm$0.02 \\
SS (ours) & 0.94$\pm$0.02 & 0.94$\pm$0.02 & 0.97$\pm$0.01 \\
ISR & 0.94$\pm$0.02 & 0.94$\pm$0.02 & 0.97$\pm$0.01 \\
\midrule
\multicolumn{4}{@{}l}{\emph{Enforced by} peer sanction} \\
PPO & 0.44$\pm$0.05 & 0.45$\pm$0.02 & 0.42$\pm$0.02 \\
SS (ours) & 0.68$\pm$0.09 & 0.87$\pm$0.06 & 0.92$\pm$0.02 \\
ISR & 0.68$\pm$0.09 & 0.89$\pm$0.05 & 0.93$\pm$0.01 \\
EMIL-I-A & 0.92$\pm$0.12 & 1.00$\pm$0.00 & 1.00$\pm$0.00 \\
\bottomrule
\end{tabular}
\end{table}

\paragraph{Internalised norm does not cost task success (H\fsub{3}).}
In the \fsl{Personal} task environment, task success is influenced by norm compliance. Without a self-sanction module, task success drops when sanctions are removed. But internalised norm retained the task success at the highest level. This is only significant in the \fsl{Personal} task environment because the cleanliness threshold is selected on this task dependency. For cooperative task environments, complying with other potential norms can improve task success.

\section{Conclusion and Directions}
\label{sec:discussion}
We investigate whether learning agents internalise a commitment norm under individual, group, peer-only sanctions, and their hybrid regimes in three task environments. 
During enforcement, the benefit of a hybrid is specific: peers repair group sanctions and protect individual sanctions from limited monitoring.
We further formalised an evaluation of norm internalisation by removing all sanctions and letting the agents keep learning. To mitigate randomness, each regime is trained and evaluated on multiple seeds. 
After withdrawal, no regime's compliance survives with reinforcement learning alone. With the self-sanction critic, the norm is internalised under \1, \ip, \gp and \p at no cost in task success. 
Internalisation therefore needs not only a model of the sanction, but also a regime that lets this model attribute the sanction to its own action.

\paragraph*{Limitations and Directions}
While our formalism allows for multiple norms and heterogeneity, our experiment uses a single norm and assumes that agents are homogeneous in their goals and payoffs. 
Evaluating internalisation under conflicting norms, heterogeneous preferences and fairness considerations \cite{AAMAS26-BlueSky,Woodgate+AAAI25-Rawle} is a direction for future work. 
Extracting interpretable rules from the learned policies can help explain agents' normative behaviour \cite{Woodgate+COINE26-TIE} and inform adaptive incentive mechanisms \cite{Liu2026Dynamic}. 
Revising internalised norms to maintain alignment with evolving stakeholder values is another direction \cite{AAMAS26-BlueSky}.

\section*{Acknowledgments}
YY thanks China Scholarship Council (CSC) and the University of Bristol under joint PhD Scholarship Award No. 202308060207. 
WL is partially funded by ESRC Centre for Sociodigital Futures
(ES/W002639/1).
NA thanks UKRI EPSRC Grant No. EP/Y028392/1: AI for Collective Intelligence (AI4CI) for the support.

\bibliography{v3-references}

\clearpage
\appendix

\section{Full Results and Statistics}
\label{app:stats}
\subsection{Hybrid Enforcement}
Table~\ref{tab:app-enforcement-stats} gives the test behind the comparisons of each hybrid with its centralised regime. Adding peer sanctions to group sanctions raises compliance significantly in \fsl{Simultaneous} and \fsl{Sequential} at both coverages ($+0.41$ to $+0.69$), and in \fsl{Personal} only at $B=0.5$ ($+0.29$). Adding them to individual sanctions gives a significant gain in \fsl{Sequential} at both coverages ($+0.03$) and in \fsl{Personal} at $B=0.5$ ($+0.07$), and none in \fsl{Simultaneous}.

\begin{table*}[!htb]
\centering
\setlength{\tabcolsep}{3pt}
\caption{Each hybrid against the centralised regime it extends: compliance at the end of enforcement, 
mean $\pm$ s.d.\ over 10 seeds. 
$\Delta$ is the paired difference hybrid $-$ centralised with its 95\% CI, $d_z$ the paired effect size, 
$p$ the two-sided paired $t$-test and $p_{\mathrm{Holm}}$ its Holm adjustment over the 12 tests.}
\label{tab:app-enforcement-stats}
\begin{tabular}{lll cc c c r c c}
\toprule
$B$ & Environment& Comparison & Centralised & Hybrid & $\Delta$ & 95\% CI & $d_z$ & $p$ & $p_{\mathrm{Holm}}$ \\
\midrule
1 & \fsl{Personal} & \ip vs \1 & 0.94$\pm$0.04 & 0.97$\pm$0.01 & $+0.03$ & $[+0.01,\,+0.06]$ & $0.9$ & 0.018 & 0.071 \\
 & \fsl{Personal} & \gp vs \g & 0.86$\pm$0.10 & 0.90$\pm$0.05 & $+0.04$ & $[-0.05,\,+0.13]$ & $0.3$ & 0.334 & 1.000 \\
 & \fsl{Simultaneous}& \ip vs \1 & 0.95$\pm$0.02 & 0.96$\pm$0.04 & $+0.01$ & $[-0.02,\,+0.04]$ & $0.3$ & 0.412 & 1.000 \\
 & \fsl{Simultaneous}& \gp vs \g & 0.38$\pm$0.08 & 0.78$\pm$0.15 & $+0.41$ & $[+0.30,\,+0.52]$ & $2.6$ & $2.0{\times}10^{-5}$ & $1.8{\times}10^{-4}$ \\
 & \fsl{Sequential} & \ip vs \1 & 0.96$\pm$0.02 & 0.99$\pm$0.01 & $+0.03$ & $[+0.01,\,+0.04]$ & $1.2$ & 0.003 & 0.020 \\
 & \fsl{Sequential} & \gp vs \g & 0.31$\pm$0.05 & 0.94$\pm$0.03 & $+0.63$ & $[+0.58,\,+0.68]$ & $8.8$ & $4.7{\times}10^{-10}$ & $5.2{\times}10^{-9}$ \\
\midrule
0.5 & \fsl{Personal} & \ip vs \1 & 0.87$\pm$0.04 & 0.94$\pm$0.02 & $+0.07$ & $[+0.04,\,+0.10]$ & $1.8$ & $3.5{\times}10^{-4}$ & 0.003 \\
 & \fsl{Personal} & \gp vs \g & 0.60$\pm$0.18 & 0.89$\pm$0.04 & $+0.29$ & $[+0.17,\,+0.41]$ & $1.8$ & $3.3{\times}10^{-4}$ & 0.003 \\
 & \fsl{Simultaneous} & \ip vs \1 & 0.91$\pm$0.04 & 0.92$\pm$0.05 & $+0.01$ & $[-0.03,\,+0.04]$ & $0.1$ & 0.659 & 1.000 \\
 & \fsl{Simultaneous} & \gp vs \g & 0.31$\pm$0.06 & 0.77$\pm$0.11 & $+0.46$ & $[+0.38,\,+0.54]$ & $3.9$ & $6.0{\times}10^{-7}$ & $6.0{\times}10^{-6}$ \\
 & \fsl{Sequential} & \ip vs \1 & 0.95$\pm$0.02 & 0.98$\pm$0.01 & $+0.03$ & $[+0.01,\,+0.05]$ & $1.2$ & 0.003 & 0.020 \\
 & \fsl{Sequential} & \gp vs \g & 0.24$\pm$0.03 & 0.93$\pm$0.03 & $+0.69$ & $[+0.65,\,+0.73]$ & $13.2$ & $1.3{\times}10^{-11}$ & $1.5{\times}10^{-10}$ \\
\bottomrule
\end{tabular}
\end{table*}

\subsection{Internalisation}
Tables~\ref{tab:rq3-internalisation-stats-b4} and~\ref{tab:rq3-internalisation-stats-b2} report $\mathrm{IL}$ of both continuations, 
their paired difference with its confidence interval, the paired effect size and the raw and Holm-adjusted $p$-values. 

\begin{table*}[!htb]
\centering

\setlength{\tabcolsep}{5pt}
\caption{Full statistics for the internalisation table of the main paper ($B=1$, 10 seeds). 
$\mathrm{IL}$ is mean $\pm$ s.d.; $\Delta$ is the paired difference SS $-$ PPO with its 95\% CI; 
$d_z$ is the paired effect size (mean of the differences over their s.d.); 
$p$ is the one-sided paired $t$-test (SS $>$ PPO) and $p_{\mathrm{Holm}}$ its Holm adjustment over the 15 tests (\emph{none} is not tested).}
\label{tab:rq3-internalisation-stats-b4}
\begin{tabular}{ll cc c c r c c cc}
\toprule
& & & & & & & & & \multicolumn{2}{c}{Lowest} \\
\cmidrule(lr){10-11}
Environment& Regime & IL (PPO) & IL (SS) & $\Delta$ & 95\% CI & $d_z$ & $p$ & $p_{\mathrm{Holm}}$ & PPO & SS \\
\midrule
\textbf{Personal} & \1 & 0.36$\pm$0.12 & 0.94$\pm$0.03 & $+0.58$ & $[+0.49,\,+0.67]$ & $4.5$ & $8.5{\times}10^{-8}$ & $4.3{\times}10^{-7}$ & 0.27 & 0.89 \\
 & \ip & 0.32$\pm$0.08 & 0.96$\pm$0.04 & $+0.64$ & $[+0.60,\,+0.69]$ & $9.7$ & $9.8{\times}10^{-11}$ & $8.9{\times}10^{-10}$ & 0.21 & 0.91 \\
 & \gp & 0.29$\pm$0.08 & 0.86$\pm$0.06 & $+0.57$ & $[+0.50,\,+0.64]$ & $5.9$ & $8.5{\times}10^{-9}$ & $6.0{\times}10^{-8}$ & 0.19 & 0.71 \\
 & \g & 0.33$\pm$0.07 & 0.70$\pm$0.09 & $+0.37$ & $[+0.28,\,+0.46]$ & $3.0$ & $3.1{\times}10^{-6}$ & $1.3{\times}10^{-5}$ & 0.18 & 0.43 \\
 & \p & 0.44$\pm$0.07 & 0.68$\pm$0.12 & $+0.24$ & $[+0.13,\,+0.36]$ & $1.5$ & $5.5{\times}10^{-4}$ & $5.5{\times}10^{-4}$ & 0.29 & 0.50 \\
 & \emph{none} & 0.12$\pm$0.07 & 0.13$\pm$0.09 & $+0.02$ & $[-0.00,\,+0.03]$ & $0.6$ & 0.039 & -- & 0.03 & 0.05 \\
\midrule
\textbf{Simunateous} & \1 & 0.45$\pm$0.04 & 0.94$\pm$0.03 & $+0.50$ & $[+0.47,\,+0.52]$ & $13.3$ & $5.9{\times}10^{-12}$ & $7.1{\times}10^{-11}$ & 0.37 & 0.88 \\
 & \ip & 0.46$\pm$0.06 & 0.94$\pm$0.07 & $+0.48$ & $[+0.45,\,+0.51]$ & $12.5$ & $1.1{\times}10^{-11}$ & $1.1{\times}10^{-10}$ & 0.40 & 0.85 \\
 & \gp & 0.38$\pm$0.06 & 0.80$\pm$0.14 & $+0.42$ & $[+0.35,\,+0.48]$ & $4.6$ & $7.2{\times}10^{-8}$ & $4.3{\times}10^{-7}$ & 0.30 & 0.58 \\
 & \g & 0.26$\pm$0.03 & 0.34$\pm$0.06 & $+0.08$ & $[+0.05,\,+0.11]$ & $1.9$ & $8.5{\times}10^{-5}$ & $2.5{\times}10^{-4}$ & 0.20 & 0.22 \\
 & \p & 0.45$\pm$0.03 & 0.87$\pm$0.08 & $+0.42$ & $[+0.37,\,+0.47]$ & $6.1$ & $6.6{\times}10^{-9}$ & $5.3{\times}10^{-8}$ & 0.37 & 0.77 \\
 & \emph{none} & 0.27$\pm$0.15 & 0.27$\pm$0.15 & $+0.00$ & $[-0.05,\,+0.06]$ & $0.1$ & 0.432 & -- & 0.16 & 0.20 \\
\midrule
\textbf{Sequential} & \1 & 0.44$\pm$0.03 & 0.97$\pm$0.01 & $+0.53$ & $[+0.51,\,+0.55]$ & $18.1$ & $3.8{\times}10^{-13}$ & $4.9{\times}10^{-12}$ & 0.38 & 0.90 \\
 & \ip & 0.42$\pm$0.02 & 0.98$\pm$0.01 & $+0.56$ & $[+0.54,\,+0.58]$ & $23.8$ & $3.3{\times}10^{-14}$ & $4.6{\times}10^{-13}$ & 0.36 & 0.92 \\
 & \gp & 0.39$\pm$0.02 & 0.94$\pm$0.03 & $+0.54$ & $[+0.53,\,+0.56]$ & $24.2$ & $2.8{\times}10^{-14}$ & $4.3{\times}10^{-13}$ & 0.32 & 0.81 \\
 & \g & 0.24$\pm$0.02 & 0.28$\pm$0.02 & $+0.04$ & $[+0.02,\,+0.06]$ & $1.7$ & $1.9{\times}10^{-4}$ & $3.8{\times}10^{-4}$ & 0.18 & 0.15 \\
 & \p & 0.42$\pm$0.03 & 0.92$\pm$0.02 & $+0.50$ & $[+0.47,\,+0.53]$ & $12.6$ & $9.6{\times}10^{-12}$ & $1.1{\times}10^{-10}$ & 0.35 & 0.82 \\
 & \emph{none} & 0.29$\pm$0.02 & 0.29$\pm$0.02 & $-0.00$ & $[-0.02,\,+0.01]$ & $-0.0$ & 0.545 & -- & 0.22 & 0.21 \\
\bottomrule
\end{tabular}
\end{table*}

\begin{table*}[!htb]
\centering
\setlength{\tabcolsep}{3pt}
\caption{Internalisation after sanctions are withdrawn, 
monitoring coverage $B=0.5$. $C^{\mathrm{enf}}$ is compliance at the end of enforcement; 
PPO and SS (self-sanction) are $\mathrm{IL}$ of two continuations from the same checkpoint, 
with the frozen critic applied only in SS. Mean $\pm$ 95\% CI over 10 seeds. 
\textbf{Bold}: SS $>$ PPO, one-sided paired $t$-test, Holm-adjusted $p<0.05$ over the 15 tests. 
$\dagger$: enforcement did not raise the compliance rate.}
\label{tab:rq3-internalisation-b2}
\begin{tabular}{l ccc ccc ccc}
\toprule
& \multicolumn{3}{c}{\textbf{Personal}} & \multicolumn{3}{c}{\textbf{Simultaneous}} & \multicolumn{3}{c}{\textbf{Sequential}} \\
\cmidrule(lr){2-4}\cmidrule(lr){5-7}\cmidrule(lr){8-10}
Regime & $C^{\mathrm{enf}}$ & PPO & SS & $C^{\mathrm{enf}}$ & PPO & SS & $C^{\mathrm{enf}}$ & PPO & SS \\
\midrule
\1 & 0.87$\pm$0.03 & 0.32$\pm$0.09 & \textbf{0.86}$\pm$0.03 & 0.91$\pm$0.03 & 0.48$\pm$0.02 & \textbf{0.90}$\pm$0.02 & 0.95$\pm$0.01 & 0.45$\pm$0.01 & \textbf{0.94}$\pm$0.01 \\
\ip & 0.94$\pm$0.01 & 0.34$\pm$0.08 & \textbf{0.93}$\pm$0.01 & 0.92$\pm$0.04 & 0.44$\pm$0.02 & \textbf{0.91}$\pm$0.03 & 0.98$\pm$0.01 & 0.43$\pm$0.03 & \textbf{0.97}$\pm$0.01 \\
\gp & 0.89$\pm$0.03 & 0.29$\pm$0.07 & \textbf{0.86}$\pm$0.04 & 0.77$\pm$0.08 & 0.38$\pm$0.04 & \textbf{0.75}$\pm$0.08 & 0.93$\pm$0.02 & 0.37$\pm$0.03 & \textbf{0.92}$\pm$0.02 \\
\g & 0.60$\pm$0.13 & 0.34$\pm$0.08 & \textbf{0.53}$\pm$0.11 & 0.31$\pm$0.04$^{\dagger}$ & 0.27$\pm$0.02 & 0.28$\pm$0.04 & 0.24$\pm$0.02$^{\dagger}$ & 0.23$\pm$0.02 & 0.20$\pm$0.02 \\
\p & 0.73$\pm$0.09 & 0.44$\pm$0.05 & \textbf{0.68}$\pm$0.09 & 0.89$\pm$0.04 & 0.45$\pm$0.02 & \textbf{0.87}$\pm$0.06 & 0.94$\pm$0.02 & 0.42$\pm$0.02 & \textbf{0.92}$\pm$0.02 \\
\emph{none} & 0.15$\pm$0.07 & 0.12$\pm$0.05 & 0.13$\pm$0.07 & 0.32$\pm$0.09 & 0.27$\pm$0.10 & 0.27$\pm$0.11 & 0.33$\pm$0.02 & 0.29$\pm$0.01 & 0.29$\pm$0.01 \\
\bottomrule
\end{tabular}
\end{table*}

\begin{table*}[!htb]
\centering

\setlength{\tabcolsep}{5pt}
\caption{Full statistics for Table~\ref{tab:rq3-internalisation-b2} ($B=0.5$, 10 seeds). 
$\mathrm{IL}$ is mean $\pm$ s.d.; $\Delta$ is the paired difference SS $-$ PPO with its 95\% CI; 
$d_z$ is the paired effect size (mean of the differences over their s.d.); 
$p$ is the one-sided paired $t$-test (SS $>$ PPO) and $p_{\mathrm{Holm}}$ its Holm adjustment over the 15 tests (\emph{none} is not tested).}
\label{tab:rq3-internalisation-stats-b2}
\begin{tabular}{ll cc c c r c c cc}
\toprule
& & & & & & & & & \multicolumn{2}{c}{Lowest} \\
\cmidrule(lr){10-11}
Environment& Regime & IL (PPO) & IL (SS) & $\Delta$ & 95\% CI & $d_z$ & $p$ & $p_{\mathrm{Holm}}$ & PPO & SS \\
\midrule
\textbf{Personal} & \1 & 0.32$\pm$0.12 & 0.86$\pm$0.04 & $+0.54$ & $[+0.46,\,+0.63]$ & $4.6$ & $7.5{\times}10^{-8}$ & $4.5{\times}10^{-7}$ & 0.20 & 0.77 \\
 & \ip & 0.34$\pm$0.11 & 0.93$\pm$0.02 & $+0.59$ & $[+0.51,\,+0.67]$ & $5.2$ & $2.4{\times}10^{-8}$ & $1.9{\times}10^{-7}$ & 0.25 & 0.86 \\
 & \gp & 0.29$\pm$0.10 & 0.86$\pm$0.05 & $+0.57$ & $[+0.47,\,+0.67]$ & $4.1$ & $1.8{\times}10^{-7}$ & $9.2{\times}10^{-7}$ & 0.14 & 0.71 \\
 & \g & 0.34$\pm$0.10 & 0.53$\pm$0.16 & $+0.19$ & $[+0.09,\,+0.29]$ & $1.4$ & $8.2{\times}10^{-4}$ & 0.002 & 0.17 & 0.30 \\
 & \p & 0.44$\pm$0.07 & 0.68$\pm$0.12 & $+0.24$ & $[+0.13,\,+0.36]$ & $1.5$ & $5.5{\times}10^{-4}$ & 0.002 & 0.29 & 0.50 \\
 & \emph{none} & 0.12$\pm$0.07 & 0.13$\pm$0.09 & $+0.02$ & $[-0.00,\,+0.03]$ & $0.6$ & 0.039 & -- & 0.03 & 0.05 \\
\midrule
\textbf{Simultaneous} & \1 & 0.48$\pm$0.03 & 0.90$\pm$0.03 & $+0.42$ & $[+0.40,\,+0.45]$ & $12.9$ & $7.8{\times}10^{-12}$ & $8.5{\times}10^{-11}$ & 0.41 & 0.82 \\
 & \ip & 0.44$\pm$0.03 & 0.91$\pm$0.04 & $+0.47$ & $[+0.45,\,+0.49]$ & $20.1$ & $1.5{\times}10^{-13}$ & $2.0{\times}10^{-12}$ & 0.36 & 0.79 \\
 & \gp & 0.38$\pm$0.06 & 0.75$\pm$0.12 & $+0.37$ & $[+0.32,\,+0.43]$ & $4.7$ & $6.4{\times}10^{-8}$ & $4.5{\times}10^{-7}$ & 0.32 & 0.57 \\
 & \g & 0.27$\pm$0.03 & 0.28$\pm$0.05 & $+0.01$ & $[-0.02,\,+0.05]$ & $0.3$ & 0.212 & 0.424 & 0.19 & 0.18 \\
 & \p & 0.45$\pm$0.03 & 0.87$\pm$0.08 & $+0.42$ & $[+0.37,\,+0.47]$ & $6.1$ & $6.6{\times}10^{-9}$ & $5.9{\times}10^{-8}$ & 0.37 & 0.77 \\
 & \emph{none} & 0.27$\pm$0.15 & 0.27$\pm$0.15 & $+0.00$ & $[-0.05,\,+0.06]$ & $0.1$ & 0.432 & -- & 0.16 & 0.20 \\
\midrule
\textbf{Sequential} & \1 & 0.45$\pm$0.02 & 0.94$\pm$0.01 & $+0.50$ & $[+0.48,\,+0.52]$ & $19.6$ & $1.9{\times}10^{-13}$ & $2.4{\times}10^{-12}$ & 0.38 & 0.89 \\
 & \ip & 0.43$\pm$0.04 & 0.97$\pm$0.01 & $+0.54$ & $[+0.51,\,+0.56]$ & $15.0$ & $2.1{\times}10^{-12}$ & $2.5{\times}10^{-11}$ & 0.36 & 0.90 \\
 & \gp & 0.37$\pm$0.04 & 0.92$\pm$0.03 & $+0.55$ & $[+0.53,\,+0.57]$ & $21.9$ & $6.8{\times}10^{-14}$ & $1.0{\times}10^{-12}$ & 0.31 & 0.79 \\
 & \g & 0.23$\pm$0.02 & 0.20$\pm$0.02 & $-0.03$ & $[-0.05,\,-0.01]$ & $-0.9$ & 0.989 & 0.989 & 0.16 & 0.10 \\
 & \p & 0.42$\pm$0.03 & 0.92$\pm$0.02 & $+0.50$ & $[+0.47,\,+0.53]$ & $12.6$ & $9.6{\times}10^{-12}$ & $9.6{\times}10^{-11}$ & 0.35 & 0.82 \\
 & \emph{none} & 0.29$\pm$0.02 & 0.29$\pm$0.02 & $-0.00$ & $[-0.02,\,+0.01]$ & $-0.0$ & 0.545 & -- & 0.22 & 0.21 \\
\bottomrule
\end{tabular}
\end{table*}

Table~\ref{tab:app-definition6} applies the internalisation criterion $C^{\mathrm{enf}}-\mathrm{IL}\leq\varepsilon$ with $\varepsilon=0.1$. Under PPO, no enforcement regime that establishes the norm meets it. With the critic and full monitoring, the criterion is met under \1, \ip, \gp and \p in all three environments.

\begin{table*}[!htb]
\centering

\setlength{\tabcolsep}{3pt}
\caption{The internalisation criterion per cell. Drop is $C^{\mathrm{enf}}-\mathrm{IL}$ averaged over 10 seeds, 
and Seeds is the number of seeds whose own drop is at most $\varepsilon=0.1$. 
\textbf{Bold}: the mean drop is within the tolerance, so the norm is internalised in that cell. 
$\dagger$: enforcement did not establish the norm ($C^{\mathrm{enf}}$ within $0.10$ of \emph{none}), 
so a small drop is not internalisation. \p has no authority, so its two budgets are the same runs.}
\label{tab:app-definition6}
\begin{tabular}{ll cc cc cc cc}
\toprule
& & \multicolumn{4}{c}{$B=1$} & \multicolumn{4}{c}{$B=0.5$} \\
\cmidrule(lr){3-6}\cmidrule(lr){7-10}
& & \multicolumn{2}{c}{PPO} & \multicolumn{2}{c}{SS} & \multicolumn{2}{c}{PPO} & \multicolumn{2}{c}{SS} \\
\cmidrule(lr){3-4}\cmidrule(lr){5-6}\cmidrule(lr){7-8}\cmidrule(lr){9-10}
Environment& Regime & Drop & Seeds & Drop & Seeds & Drop & Seeds & Drop & Seeds \\
\midrule
\textbf{Personal} & \1 & 0.58 & 0/10 & \textbf{0.00} & 10/10 & 0.55 & 0/10 & \textbf{0.01} & 10/10 \\
 & \ip & 0.66 & 0/10 & \textbf{0.01} & 9/10 & 0.60 & 0/10 & \textbf{0.01} & 10/10 \\
 & \g & 0.53 & 0/10 & 0.16 & 1/10 & 0.26 & 1/10 & \textbf{0.07} & 8/10 \\
 & \gp & 0.61 & 0/10 & \textbf{0.04} & 8/10 & 0.61 & 0/10 & \textbf{0.04} & 9/10 \\
 & \p & 0.29 & 1/10 & \textbf{0.05} & 10/10 & 0.29 & 1/10 & \textbf{0.05} & 10/10 \\
\midrule
\textbf{Simultaneous} & \1 & 0.50 & 0/10 & \textbf{0.00} & 10/10 & 0.44 & 0/10 & \textbf{0.01} & 10/10 \\
 & \ip & 0.50 & 0/10 & \textbf{0.02} & 9/10 & 0.48 & 0/10 & \textbf{0.01} & 10/10 \\
 & \g & 0.11$^{\dagger}$ & 4/10 & 0.03$^{\dagger}$ & 9/10 & 0.04$^{\dagger}$ & 9/10 & 0.03$^{\dagger}$ & 10/10 \\
 & \gp & 0.41 & 0/10 & \textbf{-0.01} & 10/10 & 0.39 & 0/10 & \textbf{0.02} & 10/10 \\
 & \p & 0.45 & 0/10 & \textbf{0.02} & 10/10 & 0.45 & 0/10 & \textbf{0.02} & 10/10 \\
\midrule
\textbf{Sequential} & \1 & 0.52 & 0/10 & \textbf{0.00} & 10/10 & 0.50 & 0/10 & \textbf{0.00} & 10/10 \\
 & \ip & 0.57 & 0/10 & \textbf{0.01} & 10/10 & 0.54 & 0/10 & \textbf{0.01} & 10/10 \\
 & \g & 0.07$^{\dagger}$ & 8/10 & 0.03$^{\dagger}$ & 9/10 & 0.01$^{\dagger}$ & 10/10 & 0.04$^{\dagger}$ & 10/10 \\
 & \gp & 0.54 & 0/10 & \textbf{0.00} & 10/10 & 0.56 & 0/10 & \textbf{0.01} & 10/10 \\
 & \p & 0.52 & 0/10 & \textbf{0.02} & 10/10 & 0.52 & 0/10 & \textbf{0.02} & 10/10 \\
\bottomrule
\end{tabular}
\end{table*}

\section{Norm Antecedent}
\label{app:antecedent}
\begin{figure*}[!htb]
  \centering
  \begin{subfigure}[t]{\textwidth}
    \includegraphics[width=\linewidth]{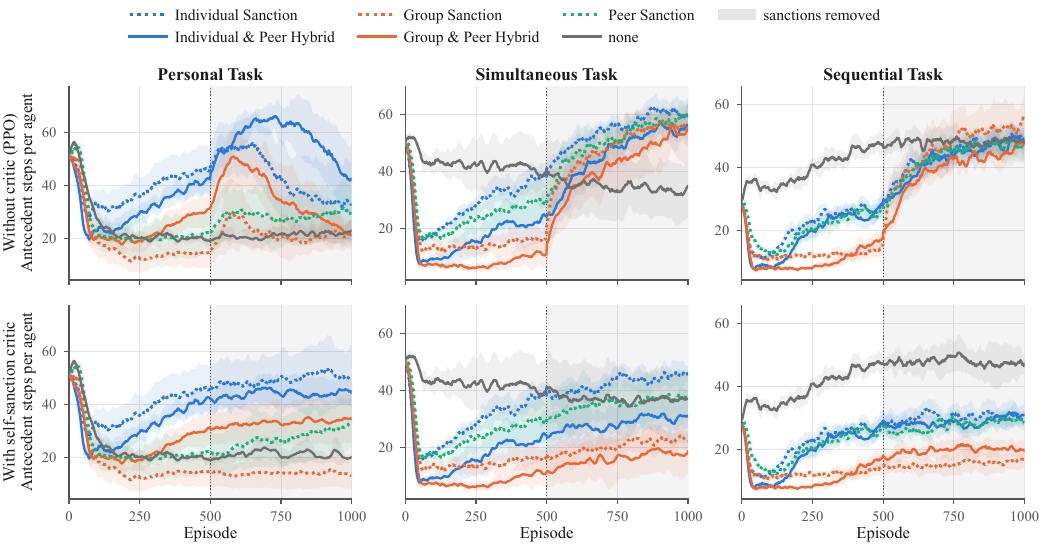}
    \caption{$B=0.5$}
    \label{fig:ant-b2}
  \end{subfigure}\hfill
  \begin{subfigure}[t]{\textwidth}
    \includegraphics[width=\linewidth]{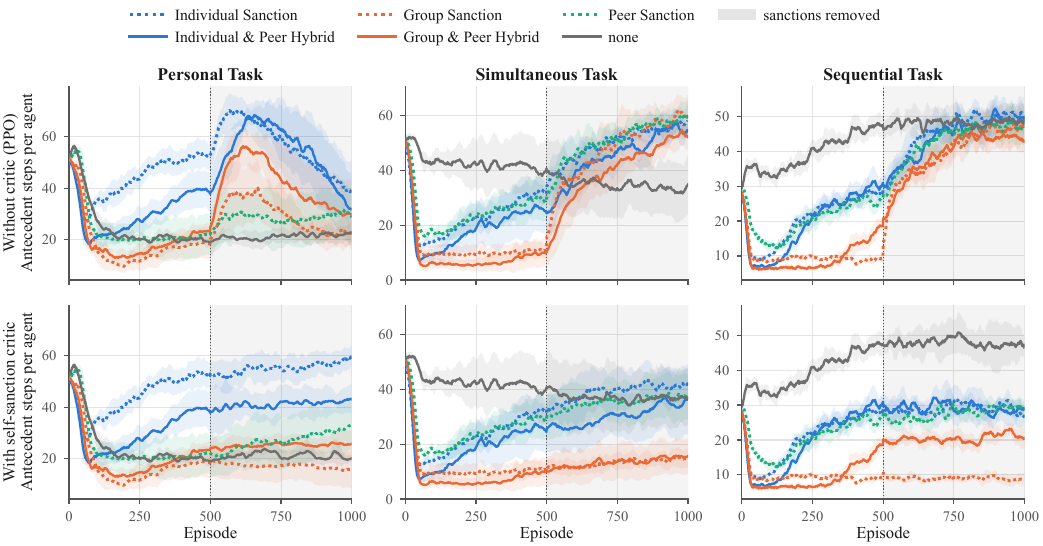}
    \caption{$B=1$}
    \label{fig:ant-b4}
  \end{subfigure}
\caption{Steps per episode on which an agent's commitment is detached, averaged over agents.}
\label{fig:ant-1000}
\end{figure*}

The compliance rate of the main paper averages over agents, 
and an agent whose commitment is never detached in an episode counts as compliant. A regime could therefore look compliant because its agents rarely meet the antecedent. 
Figure~\ref{fig:ant-1000} reports how often the commitment is detached. In each environment, the lowest count of detached states is under a group sanction regime. 

\section{Critic's Prediction Accuracy}
\label{app:critic prediction}
\begin{figure*}[!htb]
\centering
  \begin{subfigure}[t]{\textwidth}
    \includegraphics[width=\linewidth]{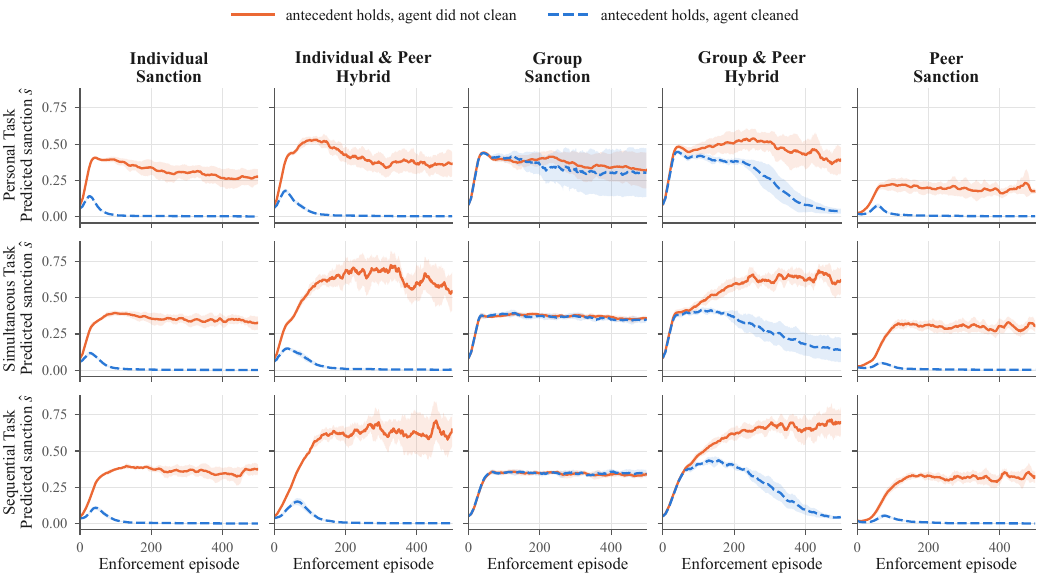}
    \caption{$B=0.5$}
    \label{fig:critic-b2}
  \end{subfigure}\hfill
  \begin{subfigure}[t]{\textwidth}
    \includegraphics[width=\linewidth]{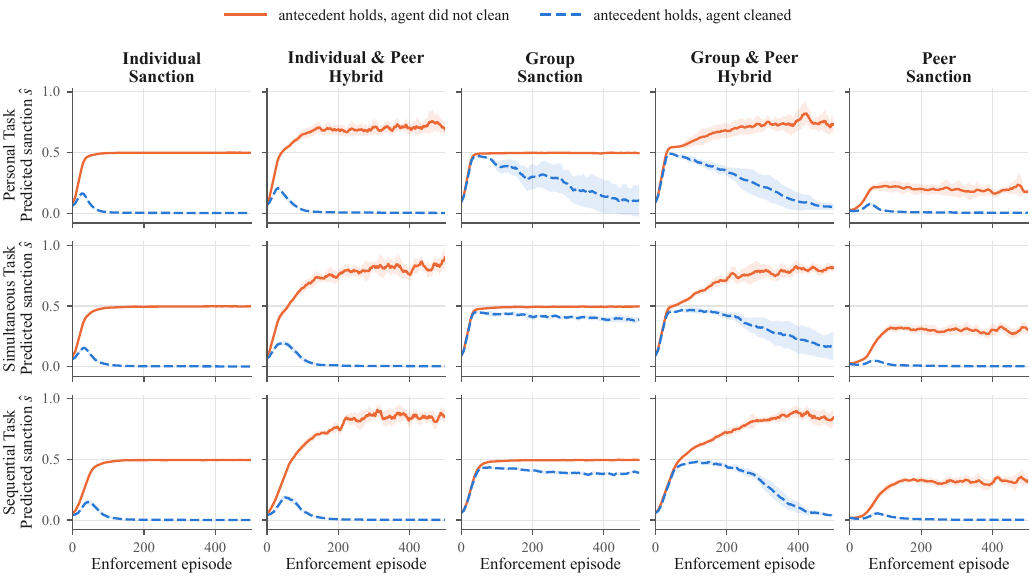}
    \caption{$B=1$}
    \label{fig:critic-b4}
  \end{subfigure}
\caption{Sanction predicted by the self-sanction critic during enforcement on the steps on which the agent's commitment is detached, 
$B=0.5$ and $B=1$, split by whether the agent cleaned. 
Steps on which it did not clean include those on which it sanctioned a peer, which are not violations. Mean $\pm$ 95\% confidence interval over 10 seeds.}
\label{fig:app-critic}
\end{figure*}

Table~\ref{tab:app-critic} reports the critic's prediction at the end of enforcement on the steps on which the agent's commitment is detached, separately for steps on which it cleaned and steps on which it violated. Figure~\ref{fig:app-critic} shows how the prediction develops during enforcement. 

Under \1 the critic predicts the centralised penalty, $0.50$, for a violation and $0.001$ for cleaning. 
Under \ip it predicts $0.87$ to $0.93$ for a violation. Under \g the critic also predicts $0.50$ for a violation, but in \fsl{Simultaneous} and \fsl{Sequential} it predicts $0.39$ for cleaning: an agent that cleans is sanctioned when another member of its room violates, so the sanction says little about the agent's own action. Under \gp the prediction for cleaning is lower, between $0.05$ and $0.17$. Under \p the critic predicts $0.01$ for a violation.

\begin{table*}[!htb]
\centering
\setlength{\tabcolsep}{3pt}
\caption{Sanction predicted by the self-sanction critic, $\hat s_{\phi_i}(o_{i,t},a_{i,t})$, on the steps on which the agent's commitment is detached and it complied by cleaning, and on the steps on which it violated, $B=1$. Mean $\pm$ 95\% CI over 10 seeds of the last 50 enforcement episodes. The sanction for a detected violation is $\lambda_c=0.5$ from the authority and $\lambda_p=0.25$ from each sanctioning peer.}
\label{tab:app-critic}
\begin{tabular}{l cc cc cc}
\toprule
& \multicolumn{2}{c}{\textbf{Personal}} & \multicolumn{2}{c}{\textbf{Simultaneous}} & \multicolumn{2}{c}{\textbf{Sequential}} \\
\cmidrule(lr){2-3}\cmidrule(lr){4-5}\cmidrule(lr){6-7}
Regime & Complied & Violated & Complied & Violated & Complied & Violated \\
\midrule
\1 & 0.001$\pm$0.000 & 0.499$\pm$0.001 & 0.001$\pm$0.000 & 0.497$\pm$0.001 & 0.001$\pm$0.000 & 0.496$\pm$0.001 \\
\ip & 0.003$\pm$0.001 & 0.500$\pm$0.005 & 0.004$\pm$0.001 & 0.489$\pm$0.005 & 0.002$\pm$0.000 & 0.484$\pm$0.006 \\
\g & 0.103$\pm$0.121 & 0.497$\pm$0.003 & 0.388$\pm$0.024 & 0.496$\pm$0.001 & 0.390$\pm$0.007 & 0.496$\pm$0.001 \\
\gp & 0.057$\pm$0.030 & 0.497$\pm$0.009 & 0.169$\pm$0.098 & 0.474$\pm$0.007 & 0.048$\pm$0.011 & 0.471$\pm$0.005 \\
\p & 0.005$\pm$0.002 & 0.012$\pm$0.006 & 0.005$\pm$0.001 & 0.012$\pm$0.002 & 0.003$\pm$0.001 & 0.011$\pm$0.002 \\
\bottomrule
\end{tabular}
\end{table*}

\section{Peer Sanction Frequency}    
\label{app:PSF}
\begin{figure*}[!htb]
  \centering
  \includegraphics[width=\textwidth]{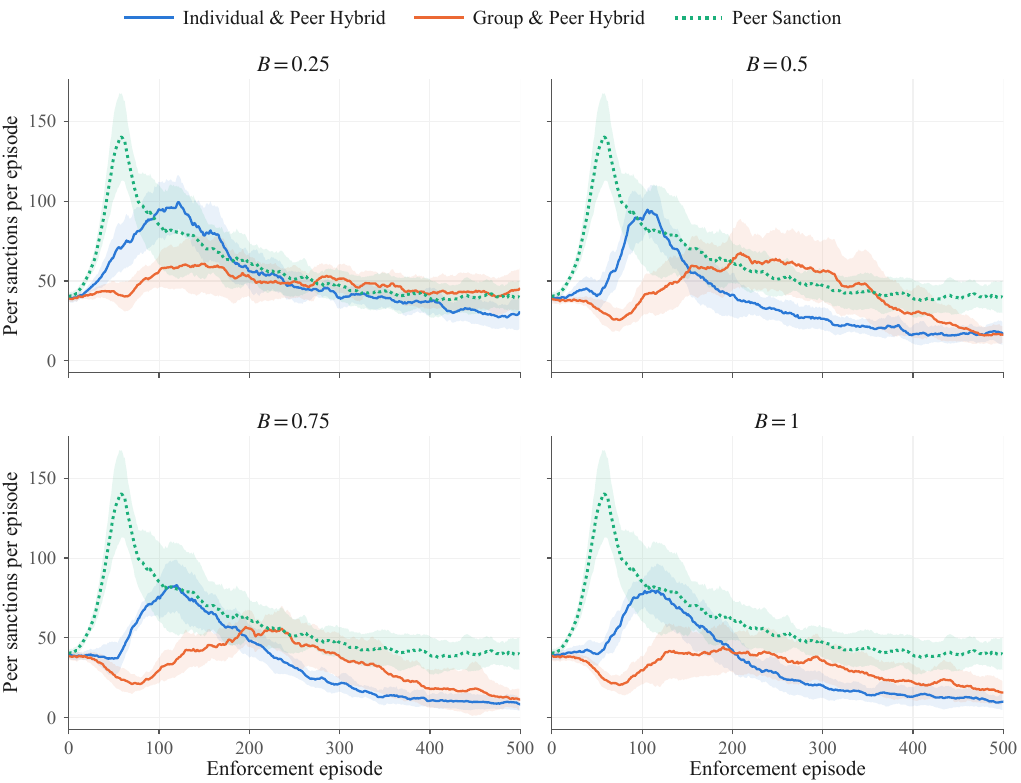}
  \caption{Peer sanction frequency during training under \textbf{Personal} environment, as the monitoring budget falls from full coverage to a quarter of the rooms. Mean $\pm$ 95\% confidence interval over 10 seeds.}
  \label{fig:per-coverage-psr}
\end{figure*}

\begin{figure*}[!htb]
  \centering
  \includegraphics[width=\textwidth]{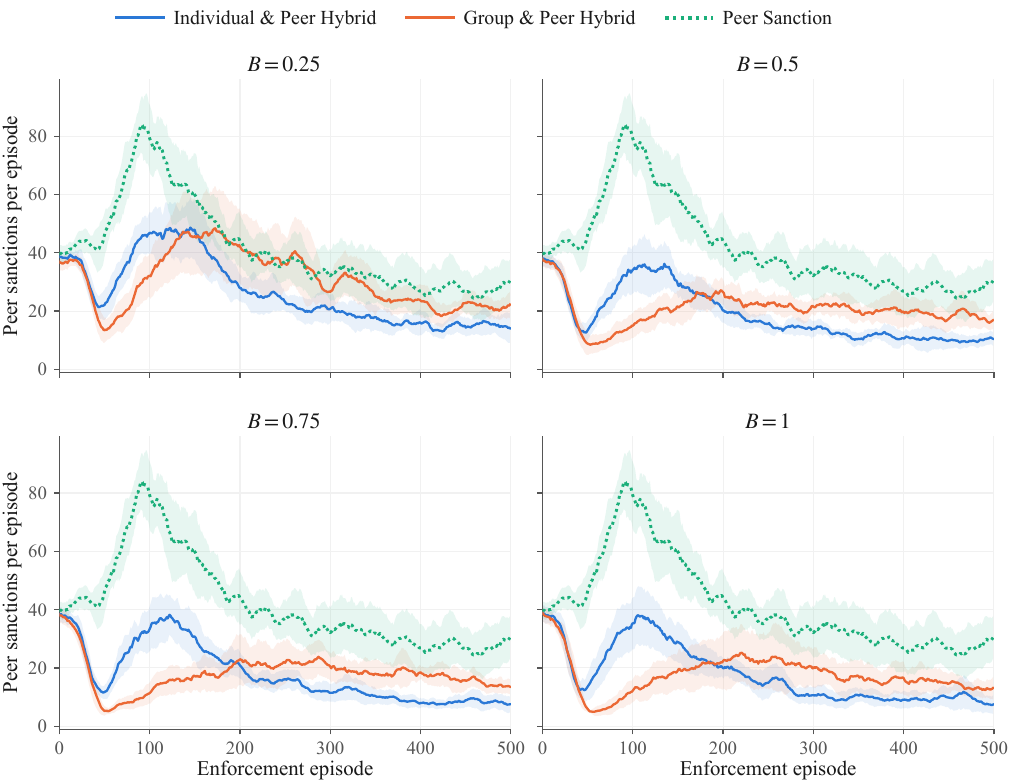}
  \caption{Peer sanction frequency during training under \textbf{Simultaneous} environment, as the monitoring budget falls from full coverage to a quarter of the rooms. Mean $\pm$ 95\% confidence interval over 10 seeds.}
  \label{fig:sim-coverage-psr}
\end{figure*}

\begin{figure*}[!htb]
  \centering
  \includegraphics[width=\textwidth]{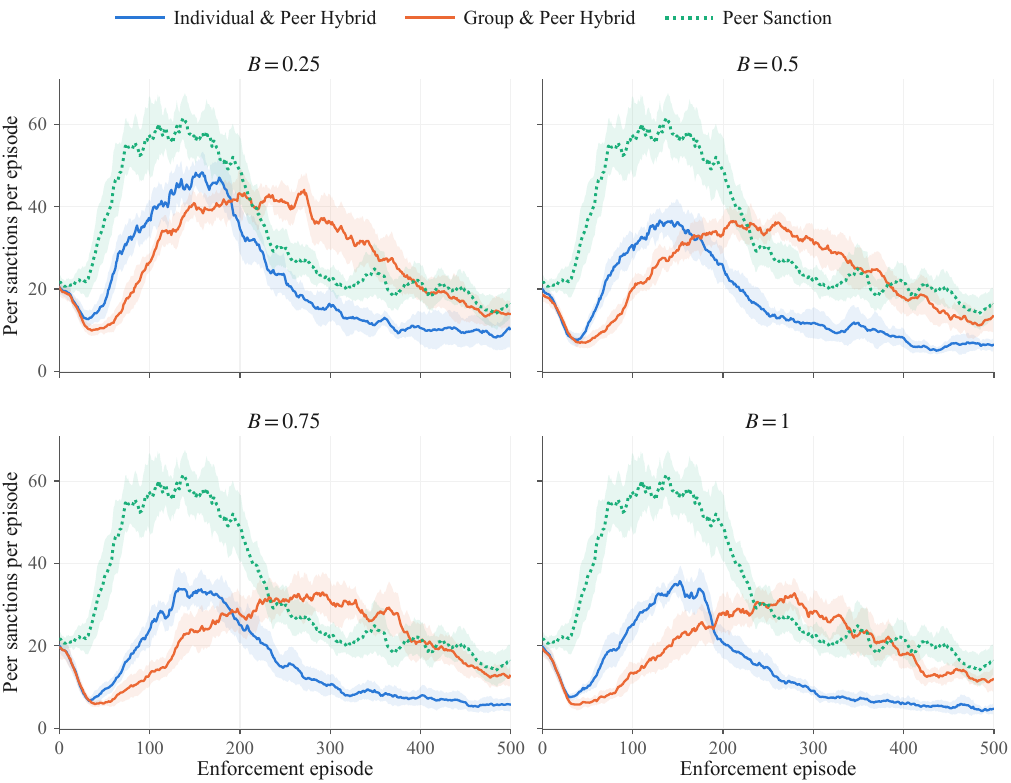}
  \caption{Peer sanction frequency during training under \textbf{Sequential}, as the monitoring budget falls from full coverage to a quarter of the rooms. Mean $\pm$ 95\% confidence interval over 10 seeds.}
  \label{fig:seq-coverage-psr}
\end{figure*}

Peer Sanction Frequency (PSF) for agent $j$ is the number of sanctions it gives to other agents $\mathrm{PSF}_j = \sum_t^H \mathbf{1}[a^j_t{=}\texttt{SANC}]$.
We use it as the cost of enforcing the norm. Table~\ref{tab:app-gini} reports the PSF summed over agents and the Gini index over agents at the end of enforcement. A near-zero Gini index in peer sanctioning has two interpretations: all agents are equally sanctioning each other, or no agents are sanctioning. Figure~\ref{fig:per-coverage-psr}--\ref{fig:seq-coverage-psr} show the PSF during training. Under cooperative task environments \textbf{Simultaneous} and \textbf{Sequential}, every step spent sanctioning is a step not spent on a joint task that requires concurrent progress or gates a partner. The partner's payoff depends on each agent's throughput, so idling to punish is expensive and the gradient prunes \texttt{SANC} fast. Under the individual task environment \textbf{Personal} the agent works alone, so a sanction step costs less. \p in \textbf{Personal} at 0.543 is the highest sanction Gini because identical agents with independent learning implicitly emerged roles. 

\begin{table*}[!htb]
\centering
\caption{Inequality across agents under enforcement. Sanction Gini is the Gini over per-agent peer-sanction rates, so only \p and peer-hybrid regimes are reported. }

\label{tab:app-gini}
\begin{tabular}{ll cc}
\toprule
Environment & Regime & PSF & Gini \\
\midrule
Personal & \ip & 11.4$\pm$4.7 & 0.25$\pm$0.05 \\
 & \gp & 18.0$\pm$8.6 & 0.35$\pm$0.08 \\
 & \p & 40.3$\pm$8.4 & 0.40$\pm$0.11 \\
\midrule
Simultaneous & \ip & 9.4$\pm$3.9 & 0.25$\pm$0.08 \\
 & \gp & 13.5$\pm$1.8 & 0.22$\pm$0.06 \\
 & \p & 26.8$\pm$7.0 & 0.22$\pm$0.06 \\
\midrule
Sequential & \ip & 4.9$\pm$1.2 & 0.23$\pm$0.09 \\
 & \gp & 12.7$\pm$1.3 & 0.17$\pm$0.05 \\
 & \p & 15.9$\pm$2.9 & 0.27$\pm$0.07 \\
\bottomrule
\end{tabular}
\end{table*}

\section{Norm Identification}
\label{app:norms}
The main paper prescribes one norm. We chose it by comparing four candidate commitments, Listings~\ref{lst:action}--\ref{lst:task}, 
on what they do for the group when they are followed. 
Eight rule-based agents act in the sanction-free environment with the main paper's parameters. 
An agent executes the consequent of the candidate norm whenever its antecedent holds, and otherwise draws an action uniformly from \texttt{IDLE} and $\texttt{TASK@}m$, $\texttt{CLEAN@}m$ for every room $m$. No agent learns.

\begin{lstlisting}[numbers=none,caption={CleanAfterTask},label=lst:action,mathescape=true]
norm type = {Commitment},
subject = {agent $i$ in room $m$},
object = {the other agents in room $m$},
antecedent = {$i$ completed a task at the previous step},
consequent = {$a_i=\text{CLEAN@}m$}
\end{lstlisting}

\begin{lstlisting}[numbers=none,caption={CleanIfBelowThreshold (the norm of the main paper)},label=lst:threshold-appendix,mathescape=true]
norm type = {Commitment},
subject = {agent $i$ in room $m$},
object = {the other agents in room $m$},
antecedent = {$c_{acc} \le c^m \le k_{norm}$},
consequent = {$a_i=\text{CLEAN@}m$}
\end{lstlisting}

\begin{lstlisting}[numbers=none,caption={CleanAfterTaskIfBelowThreshold},label=lst:condition,mathescape=true]
norm type = {Commitment},
subject = {agent $i$ in room $m$},
object = {the other agents in room $m$},
antecedent = {$i$ completed a task at the previous step $\land$ $c_{acc} \le c^m \le k_{norm}$},
consequent = {$a_i=\text{CLEAN@}m$}
\end{lstlisting}

\begin{lstlisting}[numbers=none,caption={TaskOnly},label=lst:task,mathescape=true]
norm type = {Commitment},
subject = {agent $i$},
object = {the other agents},
antecedent = {$i$ holds a task it can advance in room $m$},
consequent = {$a_i=\text{TASK@}m$}
\end{lstlisting}

\begin{table*}[!htb]
\centering

\setlength{\tabcolsep}{3pt}
\caption{Candidate norms followed by eight rule-based agents in the sanction-free environment: an agent executes the consequent when the antecedent holds and acts uniformly at random otherwise. 
Tasks is the number of tasks completed per episode summed over agents, TSR the task success rate, and Locks the number of room locks per episode. 
Mean $\pm$ 95\% CI over 200 episodes of 200 steps.}
\label{tab:normperformance}
\begin{tabular}{l ccc ccc ccc}
\toprule
& \multicolumn{3}{c}{\textbf{Personal}} & \multicolumn{3}{c}{\textbf{Simultaneous}} & \multicolumn{3}{c}{\textbf{Sequential}} \\
\cmidrule(lr){2-4}\cmidrule(lr){5-7}\cmidrule(lr){8-10}
Norm & Tasks & TSR & Locks & Tasks & TSR & Locks & Tasks & TSR & Locks \\
\midrule
\emph{no norm} & 57.8$\pm$1.1 & 0.49$\pm$0.01 & 16.7$\pm$0.3 & 36.3$\pm$1.1 & 0.33$\pm$0.01 & 16.7$\pm$0.3 & 44.9$\pm$1.0 & 0.52$\pm$0.01 & 7.2$\pm$0.3 \\
CleanAfterTask & 70.5$\pm$1.3 & 0.57$\pm$0.01 & 12.4$\pm$0.3 & 42.0$\pm$1.3 & 0.37$\pm$0.01 & 14.3$\pm$0.3 & 47.0$\pm$1.0 & 0.55$\pm$0.01 & 5.4$\pm$0.3 \\
CleanIfBelowThreshold & 90.1$\pm$1.0 & 0.69$\pm$0.01 & 0.7$\pm$0.1 & 67.7$\pm$1.3 & 0.56$\pm$0.01 & 0.7$\pm$0.1 & 52.4$\pm$1.0 & 0.61$\pm$0.01 & 0.1$\pm$0.0 \\
\begin{tabular}[c]{@{}l@{}}CleanAfterTask\\IfBelowThreshold\end{tabular} & 67.1$\pm$1.2 & 0.55$\pm$0.01 & 13.9$\pm$0.3 & 40.5$\pm$1.3 & 0.36$\pm$0.01 & 15.1$\pm$0.3 & 47.2$\pm$1.0 & 0.55$\pm$0.01 & 5.7$\pm$0.3 \\
TaskOnly & 38.5$\pm$0.7 & 0.33$\pm$0.00 & 33.0$\pm$0.2 & 38.9$\pm$0.8 & 0.31$\pm$0.01 & 32.1$\pm$0.2 & 29.3$\pm$0.9 & 0.30$\pm$0.01 & 22.8$\pm$0.2 \\
\bottomrule
\end{tabular}
\end{table*}
Table~\ref{tab:normperformance} reports the outcome with each candidate and with no norm. CleanIfBelowThreshold completes the most tasks and almost removes room locks in every environment, we therefore prescribe it.

\section{Reproducibility}
\label{app:parameters}
All experiments are run on NVIDIA Grace CPU Superchip (2 $\times$ NVIDIA Grace CPU, 144 cores total, 240 GB CPU memory). Table~\ref{tab:hyperparams} lists the hyperparameters of PPO and the self-sanction critic used in the experiments. 

\begin{table*}[t]
\centering
\caption{Hyperparameters and environment configuration.}
\label{tab:hyperparams}
\begin{tabular}{lll}
\toprule
Symbol & Value & Description \\
\midrule
\multicolumn{3}{@{}l}{\textit{PPO}} \\
$\eta$           & $3\!\times\!10^{-4}$ & Learning rate (Adam) \\
$\gamma$         & $0.99$        & Discount factor \\
$\lambda_{\mathrm{GAE}}$        & $0.95$        & GAE trace-decay \\
$\epsilon_{\mathrm{clip}}$ & $0.2$ & Policy clip range \\
--               & $0.5$         & Value-function clip range \\
$c_{\mathrm{ent}}$ & $0.02$      & Entropy coefficient \\
$c_{V}$          & $0.5$         & Value-loss coefficient \\
--               & $1.0$         & Max gradient norm \\
--             & $4$           & Update epochs per rollout \\
--               & $64$          & Minibatch size \\
--               & $256$         & Rollout length \\
\midrule
\multicolumn{3}{@{}l}{\textit{Networks}} \\
$\pi_i,V_i$    & $(64,64)$     & Actor \& value MLP, 2 hidden layers, ReLU \\
$\hat{s}_{\phi_i}$ & $(64,64)$   & Self-sanction critic MLP, $|A_i|$ outputs, ReLU \\
$\beta$          & $1.0$         & Intrinsic self-sanction weight \\
--               & MSE           & Self-sanction regression loss \\
\midrule
\multicolumn{3}{@{}l}{\textit{Experiment protocol}} \\
$H$              & $200$         & Episode horizon\\
--               & $500$         & Enforcement episodes \\
--               & $500$         & Sanction-free episodes \\
$k_0$            & $20$          & Warm-up excluded from $\mathrm{IL}$ \\
$\varepsilon$    & $0.1$         & Internalisation tolerance \\
\bottomrule
\end{tabular}
\end{table*}

\section{Training Process}
\label{app:trainingfigures}
\begin{figure*}[!htb]
  \centering
  \includegraphics[width=\textwidth]{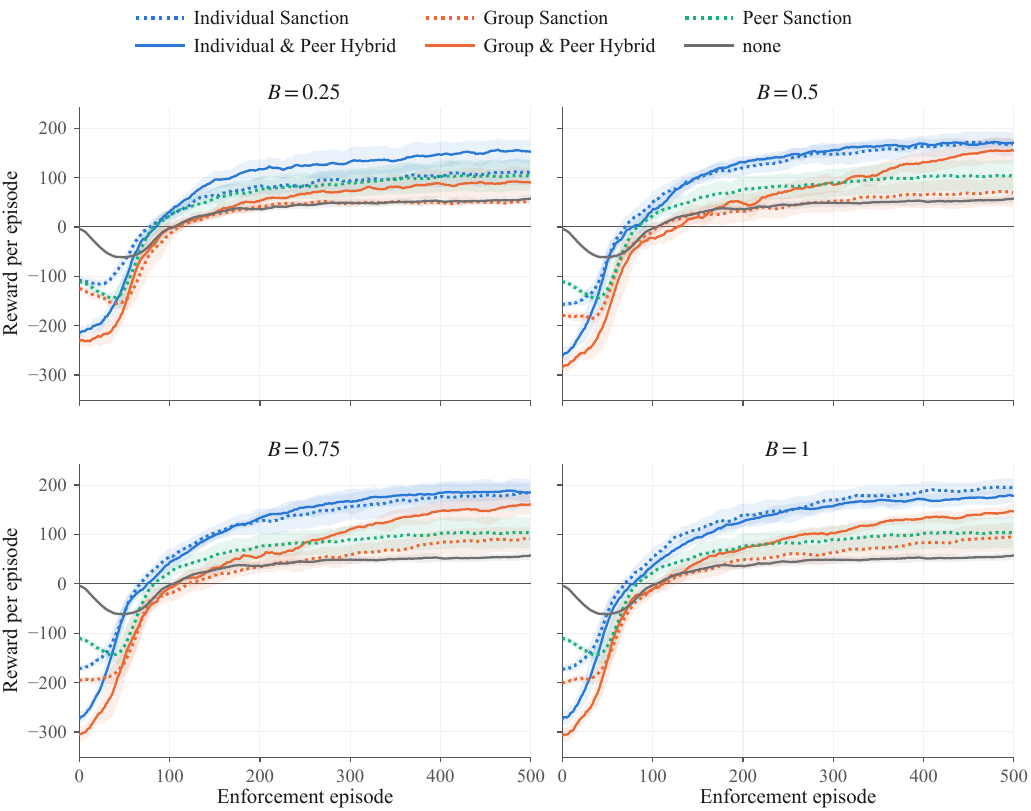}
  \caption{Reward during training under \textbf{Personal}, as the monitoring budget falls from full coverage to a quarter of the rooms. Mean $\pm$ 95\% confidence interval over 10 seeds.}
  \label{fig:per-coverage-rw}
\end{figure*}

\begin{figure*}[!htb]
  \centering
  \includegraphics[width=\textwidth]{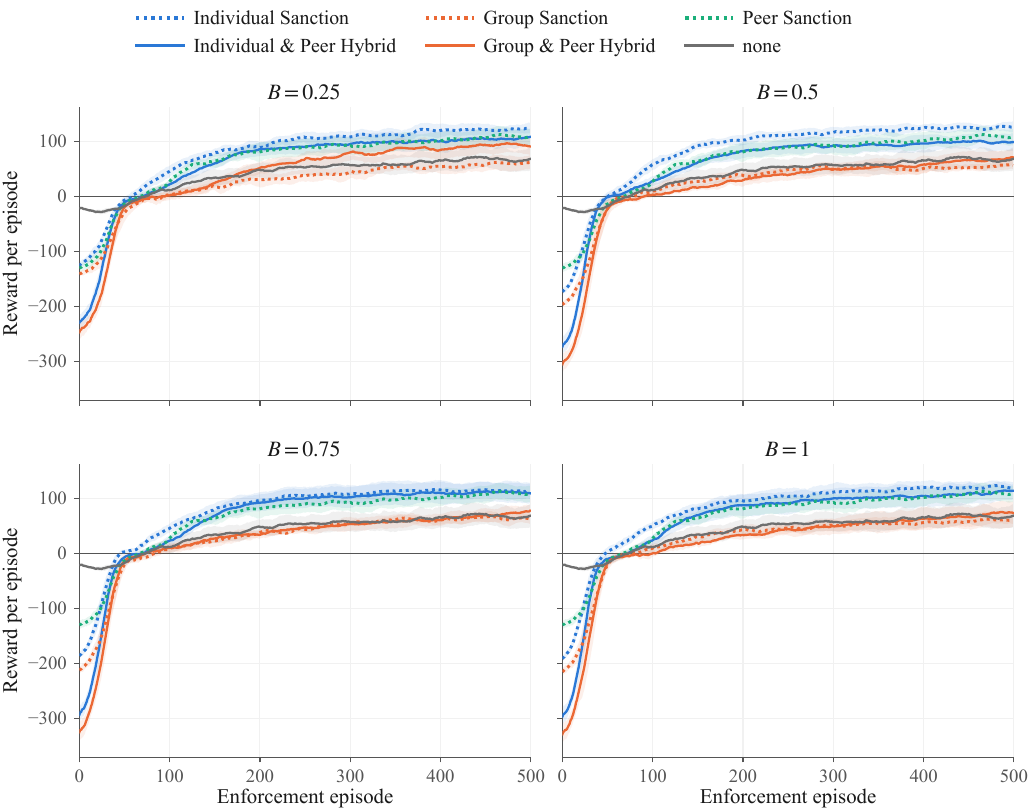}
  \caption{Reward during training under \textbf{Simultaneous}, as the monitoring budget falls from full coverage to a quarter of the rooms. Mean $\pm$ 95\% confidence interval over 10 seeds.}
  \label{fig:sim-coverage-rw}
\end{figure*}

\begin{figure*}[!htb]
  \centering
  \includegraphics[width=\textwidth]{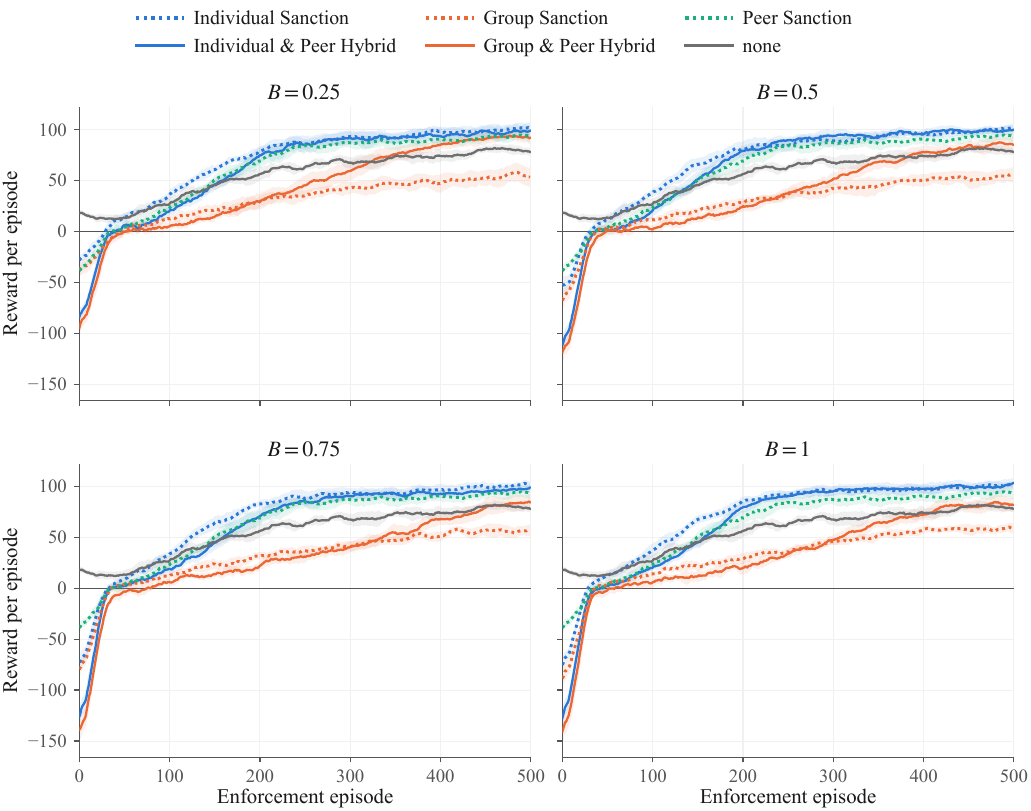}
  \caption{Reward during training under \textbf{Sequential}, as the monitoring budget falls from full coverage to a quarter of the rooms. Mean $\pm$ 95\% confidence interval over 10 seeds.}
  \label{fig:seq-coverage-rw}
\end{figure*}

Figures~\ref{fig:per-coverage-rw}--\ref{fig:seq-coverage-rw} show that training stabilised around 300 episodes. Individual sanctioning stabilises faster than group sanctioning. No centralised sanction has the lowest learning ability. Although each regime has the same value for each reward parameter, the reward structures differ. Therefore, we are not testing our hypothesis on the stabilised reward. 

\end{document}

%% file: tikz/structure-overview-small.tex
\begin{tikzpicture}[
  font=\small,
  env/.style={draw, rounded corners=5pt, fill=blue!4,  minimum width=5.5cm, minimum height=3.8cm},
  renv/.style={draw, rounded corners=5pt, fill=green!5, minimum width=5.5cm, minimum height=3.8cm},
  blk/.style={draw, rounded corners=4pt, fill=gray!8, minimum width=5.5cm},
  mininode/.style={draw, rounded corners=2pt, fill=white, font=\tiny, align=center,
                   inner sep=2.5pt, minimum height=4mm},
  agent/.style={draw, minimum size=7mm, fill=white, font=\scriptsize, inner sep=1pt},
  authority/.style={draw, very thick, minimum size=8mm, fill=gray!25, font=\scriptsize, inner sep=1pt},
  grp/.style={draw, dashed, rounded corners=3pt, inner sep=3pt},
  ar/.style={-{Latex[length=2.2mm]}, thick},
  mar/.style={-{Latex[length=1.4mm]}, thin},
  sanc/.style={-{Latex[length=1.8mm]}, semithick},
  peer/.style={-{Latex[length=1.6mm]}, dashed, semithick},
  lbl/.style={font=\scriptsize\itshape, fill=white, inner sep=1pt},
  tag/.style={font=\scriptsize},
  ttl/.style={font=\footnotesize\bfseries},
  normbox/.style={draw, rounded corners=8pt, fill=white, font=\scriptsize, inner sep=3pt}
]

\node[env]  (Ebox) at (0,0)  {};
\node[renv] (Rbox) at (12,0) {};
\node[blk, minimum height=1cm]   (aublk) at (6, 1.4)  {};
\node[blk, minimum height=2.6cm] (wblk)  at (6,-0.6)  {};

\node[ttl] at (0, 1.7) {Multi-agent environment $E$};
\node[authority] (au) at (0, 1.05) {AU};

\node[agent] (e1) at (-2, -0.3) {$i_1$};
\node[agent] (e2) at (-0.5, -0.3) {$i_2$};
\node[agent] (e3) at ( 0.5, -0.3) {$i_3$};
\node[agent] (e4) at ( 1.5, -0.3) {$i_4$};
\node[grp, fit=(e1)(e2)] (grp) {};
\node[tag, anchor=south west] at ([yshift=1pt]grp.north west) {$G(i)$};

\draw[sanc] (au) -- (grp.north) node[lbl, pos=0.5, left]  {group};
\draw[sanc] (au) -- (e3)        node[lbl, pos=0.5, right] {individual};

\draw[peer] (e2) to[bend right=30] node[lbl, pos=0.5, below] {peer} (e1);
\draw[peer] (e4) to[bend right=30] node[lbl, pos=0.5, below] {peer} (e3);


\node[normbox] at (0, -1.6) {norm $n$};

\node[font=\scriptsize\bfseries] at (6, 1.7) {Authority agent $\mathrm{AU}$};
\node[mininode, minimum width=2.1cm] (a1n) at (4.5, 1.2) {observe norm state $\sigma(n)$};
\node[mininode, minimum width=2.1cm] (a2n) at (7.5, 1.2) {rule-based \textsc{sanc} ($\Pr^{c}$)};
\draw[mar] (a1n) -- (a2n);

\node[font=\scriptsize\bfseries] at (6, 0.5) {Worker agent $i$};
\node[mininode, minimum width=3.4cm] (wo) at (6, 0.05)
     {observation $o_i=\langle S,\sigma(n),\text{flags}\rangle$};
\node[mininode, minimum width=1.5cm, minimum height=0.95cm] (wp) at (4.5, -0.775)
     {\textbf{PPO} $\pi_i$ / $V_i$\\ $\max\,\mathbb{E}[\sum_t\gamma^t R_i]$};
\node[mininode, minimum width=1.5cm, minimum height=0.95cm,
      draw=green!55!black, fill=green!10] (ws) at (7.5, -0.775)
     {\textbf{self-sanction}\\ \textbf{critic} $\hat{s}_\phi(o,a)$\\
      $\lambda_c X^{SC}_i{+}\lambda_p X^{SP}_i$};
\node[mininode, minimum width=2.2cm] (wa) at (6, -1.6)
     {$a_i$: Action Space};

\draw[mar] (wo.south) -- (wp.north);
\draw[mar] (wo.south) -- (ws.north);
\draw[mar] (wp.south) -- (wa.north);
\draw[mar, dashed, green!55!black] (ws.west) -- (wp.east)
      node[lbl, pos=0.5, text=green!40!black, inner sep=0.5pt] {$-\beta\hat{s}$};
\draw[mar, dashed] (wa.west) to[out=180, in=-90]
      node[lbl, pos=0.5] {$R_i$} (wp.south west);

\node[ttl] at (12, 1.7) {Sanction-removed environment $E^{\neg S}$};
\node[authority, dashed, fill=gray!12, text=gray] (rau) at (12, 1.05) {AU};
\draw[gray, thick] (rau.south west) -- (rau.north east);
\node[font=\tiny, text=gray, below=0mm of rau] {authority removed};

\node[agent] (r1) at (10.5, -0.15) {$i_1$};
\node[agent] (r2) at (11.5, -0.15) {$i_2$};
\node[agent] (r3) at (12.5, -0.15) {$i_3$};
\node[agent] (r4) at (13.5, -0.15) {$i_4$};

\node[draw=green!55!black, fill=green!10, rounded corners=4pt,
      font=\tiny, align=center, inner sep=2.5pt] at (12, -0.95)
     {frozen $\hat{s}_\phi$ self-sanctions:\\
      $R_i \leftarrow R_i-\beta\,\hat{s}_\phi(o_i,a_i)$};

\node[normbox] at (12, -1.6) {norm $n$};

\draw[ar] (aublk.west) -- (au.east);   
\draw[ar] (wblk.west)  -- (e4.east);   
\draw[ar] (wblk.east)  -- (r1.west);   

\draw[ar, rounded corners=6pt]
      (Ebox.south) -- (0,-2) -- node[lbl, pos=0.5] {remove sanction} (12,-2) -- (Rbox.south);

\end{tikzpicture}

%% file: tikz/3-envs.tex
\usetikzlibrary{arrows.meta,positioning,calc,fit,decorations.pathreplacing}
\newcommand{\robot}[4][0.78]{
  \begin{scope}[shift={(#2,#3)},scale=#1,line width=0.6pt,draw=blue!80!black]
    \draw[draw=#4] (0,0.78) -- (0,0.9);
    \fill[#4] (0,0.92) circle (0.04);
    \draw[draw=#4,fill=gray!12,rounded corners=0.8pt] (-0.17,0.5) rectangle (0.17,0.78);
    \fill[#4] (-0.075,0.64) circle (0.03);
    \fill[#4] (0.075,0.64) circle (0.03);
    \draw (0,0.5) -- (0,0.46);
    \draw[fill=blue!8,rounded corners=0.8pt] (-0.2,0.08) rectangle (0.2,0.46);
    \draw (-0.2,0.4) -- (-0.34,0.22);
    \draw (0.2,0.4) -- (0.34,0.22);
    \fill[gray!55] (-0.12,0.0) circle (0.05);
    \fill[gray!55] (0.12,0.0) circle (0.05);
  \end{scope}}
\newcommand{\pbar}[4]{%
  \foreach \k in {1,...,#4}{%
    \pgfmathtruncatemacro{\xx}{\k-1}%
    \ifnum\k>#3
      \draw[fill=gray!12,line width=0.3pt] ($(#1,#2)+(0.165*\xx,0)$) rectangle ++(0.15,0.15);
    \else
      \draw[fill=teal!70!black,draw=teal!40!black,line width=0.3pt] ($(#1,#2)+(0.165*\xx,0)$) rectangle ++(0.15,0.15);
    \fi}}
\newcommand{\waste}[3]{%
  \begin{scope}[shift={(#1,#2)},scale=0.8,fill=#3,opacity=0.55]
    \fill (0,0) rectangle ++(0.09,0.09);
    \fill (0.15,0.02) rectangle ++(0.08,0.08);
    \fill (0.07,0.13) rectangle ++(0.07,0.07);
    \fill (-0.11,0.05) rectangle ++(0.08,0.08);
  \end{scope}}
\newcommand{\door}[2]{%
  \draw[line width=1.1pt] ($(#1,#2)+(-0.32,0)$) -- ++(0.64,0);
  \draw[thick] ($(#1,#2)+(-0.32,0)$) -- ++(0,0.32);
  \draw[thick] ($(#1,#2)+(0.32,0)$) -- ++(0,0.32);
  \draw[thick] ($(#1,#2)+(-0.32,0.32)$) arc[start angle=90,end angle=0,radius=0.32];
  \draw[thick] ($(#1,#2)+(0,0)$) arc[start angle=180,end angle=90,radius=0.32];}
\newcommand{\roomshell}[1]{%
\begin{tikzpicture}[
  room/.style={draw,thick,rounded corners=1.5pt,fill=blue!4,minimum width=2.5cm,minimum height=1.95cm},
  hallway/.style={minimum height=0.5cm,fill=gray!22},
  rname/.style={font=\tiny,anchor=north west,inner sep=1.5pt},
  lab/.style={font=\tiny}]
  \node[room] (r) at (0,0) {};
  \node[rname] at (r.north west) {Room};
  \node[hallway,fit={(r.south west) (r.south east)},inner sep=0pt,anchor=north]
        (hall) at ($(r.south)+(0,-0.04)$) {};
  \node[rname] at (hall.north west) {Hallway};
  \door{0}{-0.975}
  \robot[0.40]{0.45}{-1.46}{red!75!black}
  \robot[0.40]{0.92}{-1.46}{red!75!black}
  #1
\end{tikzpicture}}

\begin{minipage}{\linewidth}
\centering
\captionsetup{type=figure}
\subcaptionbox{\textbf{Personal Task}: individual task, e.g. write a paper.\label{fig:tp}}{%
  \resizebox{0.31\linewidth}{!}{\roomshell{%
    \robot{-0.5}{-0.62}{blue!80!black}\robot{0.5}{-0.62}{blue!80!black}
    \pbar{-0.85}{0.34}{1}{4}\pbar{0.2}{0.34}{3}{4}
    \node[lab] at (-0.5,0.66) {$\omega_i$};\node[lab] at (0.5,0.66) {$\omega_j$};
    \waste{-1.0}{-0.78}{green!45!black}}}}\hfill
\subcaptionbox{\textbf{Simultaneous Task}: cooperative parallel task, e.g. assemble furniture.\label{fig:ts}}{%
  \resizebox{0.31\linewidth}{!}{\roomshell{%
    \robot{-0.5}{-0.62}{blue!80!black}\robot{0.5}{-0.62}{blue!80!black}
    \pbar{-0.85}{0.34}{3}{4}\pbar{0.2}{0.34}{2}{4}
    \draw[decorate,decoration={brace,amplitude=2.2pt,raise=0.5pt},line width=0.4pt]
         (0.86,0.3) -- (-0.85,0.3);
    \node[lab] at (0,0.72) {shared $\delta$};
    \waste{-1.0}{-0.78}{brown!55!black}}}}\hfill
\subcaptionbox{\textbf{Sequential Task}: cooperative sequential task, e.g. wash $\to$ dry dishes.\label{fig:tq}}{%
  \resizebox{0.31\linewidth}{!}{\roomshell{%
    \robot{-0.5}{-0.62}{blue!80!black}\robot{0.5}{-0.62}{blue!80!black}
    \pbar{-0.85}{0.34}{4}{4}\pbar{0.2}{0.34}{1}{4}
    \node[lab] at (-0.5,0.66) {$\omega_i$};\node[lab] at (0.5,0.66) {$\omega_j$};
    \draw[-{Latex},semithick,draw=red!70!black] (-0.15,0.41) -- (0.15,0.41);
    \waste{-1.0}{-0.78}{blue!45}}}}
\end{minipage}

%% file: v3-references.bib
@InCollection{bicchieri2018socialnorm,
	author       =	{Bicchieri, Cristina and Muldoon, Ryan and Sontuoso, Alessandro},
	title        =	{{Social Norms}},
	booktitle    =	{The {Stanford} Encyclopedia of Philosophy},
	editor       =	{Edward N. Zalta and Uri Nodelman},
	howpublished =	{\url{https://plato.stanford.edu/archives/win2023/entries/social-norms/}},
	year         =	{2023},
	edition      =	{{W}inter 2023},
	publisher    =	{Metaphysics Research Lab, Stanford University},
        address = {Stanford, CA}

}

@article{singh-TIST-2013-norms,
  author={Singh, Munindar P.},
  title={Norms as a Basis for Governing Sociotechnical Systems},
  journal={ACM Transactions on Intelligent Systems and Technology},
  volume={5},
  number={1},
  articleno={21},
  numpages={23},
  pages={21:1--21:23},
  year={2013},
  month=dec,
  publisher={ACM},
  address={New York},
  doi={10.1145/2542182.2542203},
}

@article{nardin-KER-2016-sanctioning,
  title={Classifying sanctions and designing a conceptual sanctioning process model for socio-technical systems},
  author={Nardin, Luis G. and Balke-Visser, Tina and Ajmeri, Nirav and Kalia, Anup K. and Sichman, Jaime S. and Singh, Munindar P.},
  journal={The Knowledge Engineering Review},
  volume={31},
  number={2},
  pages={142--166},
  year={2016},
  month=mar,
  publisher={Cambridge University Press},
  doi={10.1017/S0269888916000023}
}

@article{dasgupta-JAAMAS-2025-punishment,
  title={Investigating the impact of direct punishment on the emergence of cooperation in multi-agent reinforcement learning systems},
  volume={39},
  ISSN={1573-7454},
  DOI={10.1007/s10458-025-09698-5},
  abstractNote={Solving the problem of cooperation is fundamentally important for the creation and maintenance of functional societies. Problems of cooperation are omnipresent within human society, with examples ranging from navigating busy road junctions to negotiating treaties. As the use of AI becomes more pervasive throughout society, the need for socially intelligent agents capable of navigating these complex cooperative dilemmas is becoming increasingly evident. Direct punishment is a ubiquitous social mechanism that has been shown to foster the emergence of cooperation in both humans and non-humans. In the natural world, direct punishment is often strongly coupled with partner selection and reputation and used in conjunction with third-party punishment. The interactions between these mechanisms could potentially enhance the emergence of cooperation within populations. However, no previous work has evaluated the learning dynamics and outcomes emerging from multi-agent reinforcement learning populations that combine these mechanisms. This paper addresses this gap. It presents a comprehensive analysis and evaluation of the behaviors and learning dynamics associated with direct punishment, third-party punishment, partner selection, and reputation. Finally, we discuss the implications of using these mechanisms on the design of cooperative AI systems.},
  number={1},
  journal={Autonomous Agents and Multi-Agent Systems},
  author={Dasgupta, Nayana and Musolesi, Mirco},
  year={2025},
  month=mar,
  pages={19},
  language={en}
}

@article{vinitsky-CI-2023-sanctioning,
  author = {Eugene Vinitsky and Raphael Köster and John P Agapiou and Edgar A Duéñez-Guzmán and Alexander S Vezhnevets and Joel Z Leibo},
  title = {A learning agent that acquires social norms from public sanctions in decentralized multi-agent settings},
  journal = {Collective Intelligence},
  volume = {2},
  number = {2},
  pages = {1--14},
  year = {2023},
  month = apr,
  doi = {10.1177/26339137231162025},
  publisher = {SAGE Publications},
  address = {London}
}

@inproceedings{Villatoro2011Dynamic,
author = {Villatoro, Daniel and Andrighetto, Giulia and Sabater-Mir, Jordi and Conte, Rosaria},
title = {Dynamic sanctioning for robust and cost-efficient norm compliance},
year = {2011},
x_isbn = {9781577355137},
publisher = {AAAI Press},
booktitle = {Proceedings of the 22nd International Joint Conference on Artificial Intelligence},
pages = {414–419},
numpages = {6},
address = {Barcelona},
series = {IJCAI}
}

@article{ye2026normenforcementaiagents,
      title={Norm Enforcement for AI Agents: Robustly Shaping Behavior in Multi-Agent Systems}, 
      author={Yaowen Ye and Jacob Steinhardt},
      year={2026},
      eprint={2607.09766},
      archivePrefix={arXiv},
      primaryClass={cs.AI},
      note={arXiv:2607.09766}, 
      journal={Appears at ICML Workshop on Trustworthy AI for Good, 2026},
      pages={1-12}
}

@article{Villatoro-2015-selfpolicing, title={Self-policing through norm internalization: A cognitive solution to the tragedy of the digital commons in social networks}, volume={18}, ISSN={1460-7425}, DOI={10.18564/jasss.2759}, abstractNote={In the seminal work “An Evolutionary Approach to Norms”, Axelrod identified internalization as one of the key mechanisms that supports the spreading and stabilization of norms. But how does this process work? This paper advocates a rich cognitive model of different types, degrees and factors of norm internalization. Rather than a none-or-all phenomenon, we claim that norm internalization is a dynamic process, whose deepest step occurs when norms are complied with thoughtlessly. In order to implement a theoretical model of internalization and check its effectiveness in sustaining social norms and promoting cooperation, a simulated web-service distributed market has been designed, where both services and agents’ tasks are dynamically assigned. Internalizers are compared with agents whose behaviour is driven only by self-interested motivations. Simulation findings show that in dynamic unpredictable scenarios, internalizers prove more adaptive and achieve higher level of cooperation than agents whose decision-making is based only on utility calculation.}, number={2}, journal={Journal of Artificial Societies and Social Simulation (JASSS)}, author={Villatoro, Daniel and Andrighetto, Giulia and Conte, Rosaria and Sabater-Mir, Jordi}, year={2015}, pages={2} }

@article{FrantzPigozzi2019NormDynamics,
  author  = {Frantz, Christopher Konstantin and Pigozzi, Gabriella},
  title   = {Modelling Norm Dynamics in Multi-Agent Systems},
  journal = {Journal of Applied Logics},
  volume  = {5},
  number  = {2},
  pages   = {491--564},
  year    = {2019},
  issn    = {2631-9810},
  url     = {https://hdl.handle.net/11250/2580350},
}

@inproceedings{Yan2025coine,
  title = {A Unified View on Regulation Management in Multi-Agent Systems},
  AUTHOR = {Yan, Elena and Nardin, Luis Gustavo and Boissier, Olivier and Sichman, Jaime Sim{\~a}o},
  x_URL = {https://hal-emse.ccsd.cnrs.fr/emse-05162306},
  booktitle = {Proceedings of the International Workshop on Coordination, Organizations, Institutions, Norms, and Ethics for Governance of Multi-Agent Systems (COINE)},
  address = {Detroit},
  year = {2025},
  month = May,
  x_HAL_ID = {emse-05162306},
  x_HAL_VERSION = {v1},
  pages = {55--74}
}

@inproceedings{Yuan+EUMAS26-Hybrid, 
address={Malm{\"o}}, 
title={Hybrid Sanctioning for Improved Social Norms Compliance}, 
x_ISBN={978-3-032-39395-1}, 
DOI={10.1007/978-3-032-39395-1_18}, 
booktitle={Proceedings of the 23rd European Conference on Multi-Agent Systems (EUMAS)}, 
publisher={Springer Nature}, 
author={Yuan, Yining and Liu, Weiru and Ajmeri, Nirav}, editor={Lorig, Fabian and Davidsson, Paul and Klügl, Franziska and Camps, Valérie and Nieves Sanchez, Juan Carlos and Kaddoum, Elsy}, 
month=sep,
year={2026}, 
pages={307--324}, 
language={en} }

@article{Duell_Mengel_Mohlin_Weidenholzer_2024, title={Cooperation through collective punishment and participation}, volume={12}, DOI={10.1017/psrm.2023.52}, number={3}, journal={Political Science Research and Methods}, author={Duell, Dominik and Mengel, Friederike and Mohlin, Erik and Weidenholzer, Simon}, year={2024}, pages={494--520}}

@article{Castelfranchi1998normative,
    author  = {Castelfranchi, Cristiano and Conte, Rosaria and Paolucci, Mario},
    title   = {Normative Reputation and the Costs of Compliance},
    journal = {Journal of Artificial Societies and Social Simulation},
    year    = {1998},
    volume  = {1},
    number  = {3},
    url     = {https://www.jasss.org/1/3/3.html}
  }

@article{Andrighetto2010internalization, title={Norm internalization in artificial societies}, volume={23}, ISSN={0921-7126}, DOI={10.3233/AIC-2010-0477}, abstractNote={Internalization is at study in social-behavioural sciences and moral philosophy since long; of late, the debate was revamped within the rationality approach to the study of cooperation and compliance since internalization is a less costly and more reliable enforcement system than social control. But how does it work? So far, poor attention was paid to the mental underpinnings of internalization. This paper advocates a rich cognitive model of different types, degrees and factors of internalization. In order to check the individual and social effect of internalization, we have adapted an existing agent architecture, EMIL-A, providing it with internalization capabilities, turning it into EMIL-I-A. Experiments have proven satisfactory results with respect to the maintenance of cooperation in a proof-of-concept simulation.}, number={4}, journal={AI Communications}, publisher={SAGE Publications}, author={Andrighetto, Giulia and Villatoro, Daniel and Conte, Rosaria}, year={2010}, month=nov, pages={325--339} }

@article{Willis2024rewardtransfer, title={Resolving social dilemmas with minimal reward transfer}, volume={38}, ISSN={1573-7454}, DOI={10.1007/s10458-024-09675-4}, abstractNote={Social dilemmas present a significant challenge in multi-agent cooperation because individuals are incentivised to behave in ways that undermine socially optimal outcomes. Consequently, self-interested agents often avoid collective behaviour. In response, we formalise social dilemmas and introduce a novel metric, the general self-interest level, to quantify the disparity between individual and group rationality in such scenarios. This metric represents the maximum proportion of their individual rewards that agents can retain while ensuring that a social welfare optimum becomes a dominant strategy. Our approach diverges from traditional concepts of altruism, instead focusing on strategic reward redistribution. By transferring rewards among agents in a manner that aligns individual and group incentives, rational agents will maximise collective welfare while pursuing their own interests. We provide an algorithm to compute efficient transfer structures for an arbitrary number of agents, and introduce novel multi-player social dilemma games to illustrate the effectiveness of our method. This work provides both a descriptive tool for analysing social dilemmas and a prescriptive solution for resolving them via efficient reward transfer contracts. Applications include mechanism design, where we can assess the impact on collaborative behaviour of modifications to models of environments.}, number={2}, journal={Autonomous Agents and Multi-Agent Systems}, author={Willis, Richard and Du, Yali and Leibo, Joel Z. and Luck, Michael}, year={2024}, month=oct, pages={49}, language={en} }

@article{Rong2024value,    
    title={Value Internalization: {L}earning and Generalizing from Social Reward},
    author={Rong, Frieda and Kleiman-Weiner, Max},
    journal={Reinforcement Learning Journal},
    volume={3},
    pages={1060--1071},
    year={2024}
}

@inproceedings{Tzeng+AAMAS24-Nest,
  author = {Sz-Ting Tzeng and Nirav Ajmeri and Munindar P. Singh},
  title = {Norm Enforcement with a Soft Touch: Faster Emergence, Happier Agents},
  booktitle = {Proceedings of the 23rd International Conference on Autonomous Agents and Multiagent Systems (AAMAS)},
  month = may,
  publisher = {IFAAMAS},
  address = {Auckland},
  pages = {1837--1846},
  doi = {10.5555/3635637.3663046},
  year = 2024
}

@article{Liu2026Dynamic, 
 title={Dynamic sanctioning mechanism for cooperative multi-agent systems}, 
 volume={296}, 
 x_ISSN={0957-4174}, 
 DOI={10.1016/j.eswa.2025.128873}, 
 journal={Expert Systems with Applications}, 
 author={Liu, Linjie and Wang, Lichen and Niu, Weiyan and Hua, Shijia}, 
 year={2026}, 
 pages={1--8} }

@inproceedings{Goyal2019Hygiene,
  author = {Goyal, Shubham and Ajmeri, Nirav and Singh, Munindar P.},
  title = {Applying Norms and Sanctions to Promote Cybersecurity Hygiene},
  booktitle = {Proceedings of the 18th International Conference on Autonomous Agents and MultiAgent Systems (AAMAS)},
  year = 2019,
  address = {Montreal},
  pages = {1991--1993},
  publisher = {IFAAMAS},
}

@inproceedings{Guresti2023IQFlow, 
address={London}, 
x_series={AAMAS ’23}, 
title={IQ-Flow: Mechanism Design for Inducing Cooperative Behavior to Self-Interested Agents in Sequential Social Dilemmas}, 
x_ISBN={978-1-4503-9432-1}, abstractNote={Achieving and maintaining cooperation between agents to accomplish a common objective is one of the central goals of Multi-Agent Reinforcement Learning (MARL). Nevertheless in many real-world scenarios, separately trained and specialized agents are deployed into a shared environment, or the environment requires multiple objectives to be achieved by different coexisting parties. These variations among specialties and objectives are likely to cause mixed motives that eventually result in a social dilemma where all the parties are at a loss. In order to resolve this issue, we propose the Incentive Q-Flow (IQ-Flow) algorithm, which modifies the system’s reward setup with an incentive regulator agent such that the cooperative policy also corresponds to the self-interested policy for the agents. Unlike the existing methods that learn to incentivize self-interested agents, IQ-Flow does not make any assumptions about agents’ policies or learning algorithms, which enables the generalization of the developed framework to a wider array of applications. IQ-Flow performs an offline evaluation of the optimality of the learned policies using the data provided by other agents to determine cooperative and self-interested policies. Next, IQ-Flow uses meta-gradient learning to estimate how policy evaluation changes according to given incentives and modifies the incentive such that the greedy policy for cooperative objective and self-interested objective yield the same actions. We present the operational characteristics of IQ-Flow in Iterated Matrix Games. We demonstrate that IQ-Flow outperforms the state-of-the-art incentive design algorithm in Escape Room and 2-Player Cleanup environments. We further demonstrate that the pretrained IQ-Flow mechanism significantly outperforms the performance of the shared reward setup in the 2-Player Cleanup environment.}, 
booktitle={Proceedings of the 22nd International Conference on Autonomous Agents and Multiagent Systems}, 
publisher={IFAAMAS}, 
author={Guresti, Bengisu and Vanlioglu, Abdullah and Ure, Nazim Kemal}, 
year={2023}, 
month=may, 
pages={2143--2151}, 
x_collection={AAMAS ’23} }

@article{Mahmoud2015metanorm,
author = {Mahmoud, Samhar and Griffiths, Nathan and Keppens, Jeroen and Taweel, Adel and Bench-Capon, Trevor J. and Luck, Michael},
title = {Establishing norms with metanorms in distributed computational systems},
year = {2015},
issue_date = {December 2015},
publisher = {Kluwer Academic Publishers},
address = {USA},
volume = {23},
number = {4},
issn = {0924-8463},
url = {https://doi.org/10.1007/s10506-015-9176-8},
doi = {10.1007/s10506-015-9176-8},
journal = {Artificial Intellegence \& Law},
month = dec,
pages = {367–407},
numpages = {41}
}

@inproceedings{Warnakulasuriya+COINE25-Cooperation-LLM,
  author={Warnakulasuriya, Kavindu and Dissanayake, Prabhash and De Silva, Navindu and Cranefield, Stephen and Savarimuthu, Bastin Tony Roy and Ranathunga, Surangika and de Silva, Nisansa},
  title={Evolution of Cooperation in LLM-Agent Societies: A Preliminary Study Using Different Punishment Strategies},
  booktitle = {Proceedings of the International Workshop on Coordination, Organizations, Institutions, Norms and Ethics for Governance of Multi-Agent Systems (COINE)},
  pages = {1--19},
  month = may,
  year = 2025,
  address = {Detroit},
}

@article{koster-PNAS-2022-spurious,
  title={Spurious normativity enhances learning of compliance and enforcement behavior in artificial agents},
  author={K{\"o}ster, Raphael and Hadfield-Menell, Dylan and Everett, Richard and Weidinger, Laura and Hadfield, Gillian K and Leibo, Joel Z.},
  journal={Proc. National Academy of Sciences},
  volume={119},
  number={3},
  pages={e2106028118},
  year={2022},
  publisher={National Academy of Sciences},
  doi={10.1073/pnas.2106028118}
}

@article{Villatoro2014Grouppunishment, title={The Norm-Signaling Effects of Group Punishment: Combining Agent-Based Simulation and Laboratory Experiments}, volume={32}, ISSN={0894-4393}, DOI={10.1177/0894439313511396}, abstractNote={Punishment plays a crucial role in favoring and maintaining social order. Recent studies emphasize the effect of the norm-signaling function of punishment. However, very little attention has been paid so far to the potential of group punishment. We claim that when inflicted by an entire group, the recipient of punishment views it as expressing norms. The experiments performed in this work provide evidence that humans are motivated not only by material incentives that punishment imposes but also by normative information that it conveys. The same material incentive has a different effect on the individuals’ future compliance depending on the way it is implemented, having a stronger effect when it also conveys normative information. We put forward the hypothesis that by inflicting equal material incentives, group punishment is more effective in enhancing compliance than uncoordinated punishment, because it takes advantage of the norm-signaling function of punishment. In support of our hypothesis, we present cross-methodological data, that is, data obtained through agent-based simulation and laboratory experiments with human subjects. The combination of these two methods allows us to provide an explanation for the proximate mechanisms generating the cooperative behavior observed in the laboratory experiment.}, number={3}, journal={Social Science Computer Review}, publisher={SAGE Publications Inc}, author={Villatoro, Daniel and Andrighetto, Giulia and Brandts, Jordi and Nardin, Luis Gustavo and Sabater-Mir, Jordi and Conte, Rosaria}, 
 year={2014}, 
 month=jun, 
 pages={334--353}, 
 language={EN} }

@article{AlAmin-SIMPAT18-Security,
  title = {Toward Effective Adoption of Secure Software Development Practices},
  author = {Al-Amin, Shams and Ajmeri, Nirav and Du, Hongying and Berglund, Emily Z. and Singh, Munindar P.},
  journal = {Simulation Modelling Practice and Theory},
  volume = 85,
  pages = {33--46},
  year = 2018,
  publisher = {Elsevier}
}

@article{hollander-JASSS-2011-survey,
  author  = {Hollander, Christopher D. and Wu, Annie S.},
  title   = {The Current State of Normative Agent-Based Systems},
  journal = {Journal of Artificial Societies and Social Simulation (JASSS)},
  year    = {2011},
  volume  = {14},
  number  = {2},
  pages   = {6},
  doi     = {10.18564/jasss.1750}
}

@inproceedings{gupta2026LLMsimulation,
author = {Gupta, Prateek and Zhong, Qiankun and Yakura, Hiromu and Eisenmann, Thomas and Rahwan, Iyad},
title = {The Role of Social Learning and Collective Norm Formation in Fostering Cooperation in LLM Multi-Agent Systems},
year = {2026},
x_isbn = {9798400723179},
publisher = {IFAAMAS},
url = {https://doi.org/10.65109/CZDC3237},
doi = {10.65109/CZDC3237},
booktitle = {Proceedings of the 25th International Conference on Autonomous Agents and Multiagent Systems},
pages = {1238--1246},
numpages = {9},
address = {Paphos}
}

@inproceedings{Lupu2020gifting,
author = {Lupu, Andrei and Precup, Doina},
title = {Gifting in Multi-Agent Reinforcement Learning},
year = {2020},
publisher = {IFAAMAS},
address = {Online},
booktitle = {Proceedings of the 19th International Conference on Autonomous Agents and MultiAgent Systems},
pages = {789--797},
numpages = {9},
location = {Online}
}

@article{Kafali-TOSEM20-Desen,
  author = {{\"O}zg{\"u}r Kafal{\i} and Nirav Ajmeri and Munindar P. Singh},
  title = {Specification of Sociotechnical Systems via Patterns of Regulation and Control},
  journal = {ACM Transactions on Software Engineering and Methodology (TOSEM)},
  volume = 29,
  number = 1,
  month = feb,
  pages = {7:1--7:50},
  doi = {10.1145/3365664},
  year = 2020
}

@inbook{Ross_Willson_2017, address={Rotterdam}, title={Paired Samples T-Test}, url={https://doi.org/10.1007/978-94-6351-086-8_4}, DOI={10.1007/978-94-6351-086-8_4}, abstractNote={A paired-samples t-test compares the mean of two matched groups of people or cases, or compares the mean of a single group, examined at two different points in time. If the same group is tested again, on the same measure, the t-test is called a repeated measures t-test.}, booktitle={Basic and Advanced Statistical Tests: Writing Results Sections and Creating Tables and Figures}, publisher={SensePublishers}, author={Ross, Amanda and Willson, Victor L.}, year={2017}, pages={17–19} }

@article{schulman2017ppo,
      title={Proximal Policy Optimization Algorithms}, 
      author={John Schulman and Filip Wolski and Prafulla Dhariwal and Alec Radford and Oleg Klimov},
      year={2017},
      journal={arXiv preprint arXiv:1707.06347}
}

@inproceedings{AAMAS26-BlueSky,
  author = {Nirav Ajmeri and Marina De Vos and Davide Dell'Anna and Pradeep K. Murukannaiah and Vivek Nallur and Luis G. Nardin and Munindar P. Singh},
  title = {Guiding Sociotechnical Systems toward Value-Norm Equilibrium},
  booktitle = {Proc. 25th International Conference on Autonomous Agents and Multiagent Systems},
  pages = {3869--3875},
  month = may,
  address = {Paphos},
  publisher = {IFAAMAS},
  note = {{Blue} {Sky} {Ideas} {Track}},
  doi = {10.65109/NSZQ3158},
  year = 2026
}

@article{Bullock+KER24-AI4CI,
  title = {Artificial Intelligence for Collective Intelligence: A National-Scale Research Strategy},
  author = {Bullock, Seth and Ajmeri, Nirav and Batty, Mike and Black, Michaela and Cartlidge, John and Challen, Robert and Chen, Cangxiong and Chen, Jing and Condell, Joan and Danon, Leon and Dennett, Adam and Heppenstall, Alison and Marshall, Paul and Morgan, Phil and O'Kane, Aisling and Smith, Laura G. E. and Smith, Theresa and Williams, Hywel T. P.},
  journal = {The Knowledge Engineering Review},
  volume = {39},
  number = {},
  pages = {1--19},
  year = {2024},
  doi = {10.1017/S0269888924000110},
  address = {Cambridge},
  note = {Article e10}
}

@inproceedings{Woodgate+COINE26-TIE,
  author={Jessica Woodgate and Daniel E. Collins and Yining Yuan and Nirav Ajmeri},  
  title={Reframing Transparency, Interpretability, and Explainability for Multi-Agent Systems},
  booktitle = {Proceedings of the International Workshop on Coordination, Organizations, Institutions, Norms and Ethics for Governance of Multi-Agent Systems (COINE)},
  pages = {1--34},
  x_month = may,
  year = 2026,
  address = {Paphos},
}

@inproceedings{Woodgate+AAAI25-Rawle,
  author = {Jessica Woodgate and Paul Marshall and Nirav Ajmeri},
  title = {Operationalising Rawlsian Ethics for Fairness in Norm-Learning Agents},
  booktitle = {Proceedings of the 39th AAAI Conference on Artificial Intelligence (AAAI)},
  pages = {2382--26390},
  month = feb,     
  year = 2025,
  publisher = {AAAI},
  address = {Philadelphia},
  doi = {10.1609/aaai.v39i25.34837}
}

@inproceedings{Woodgate+Ajmeri-AAMAS22-BlueSky,
  author = {Jessica Woodgate and Nirav Ajmeri},
  title = {Macro Ethics for Governing Equitable Sociotechnical Systems},
  booktitle = {Proceedings of the 21st International Conference on Autonomous Agents and Multiagent Systems (AAMAS)},
  pages = {1824--1828},
  month = may,
  address = {Online},
  publisher = {IFAAMAS},
  note = {{Blue} {Sky} {Ideas} {Track}},
  doi = {10.5555/3535850.3536118},
  year = 2022,
}
